\documentclass[11pt,letterpaper]{article}

\usepackage[T1]{fontenc}
\usepackage[utf8]{inputenc}
\usepackage{lmodern}
\usepackage[margin=1in]{geometry}
\usepackage{amsmath,amssymb,amsthm,mathtools}
\usepackage{microtype}
\usepackage{enumitem}
\usepackage{booktabs,array}
\usepackage{xcolor}
\usepackage{hyperref}
\usepackage{cleveref}
\usepackage{aliascnt}
\usepackage{needspace}
\usepackage{tikz}
\usetikzlibrary{arrows.meta,positioning,calc,decorations.pathreplacing,decorations.pathmorphing}
\usepackage{algorithm}
\usepackage{algpseudocode}
\usepackage[most]{tcolorbox}

\newif\ifshownotes
\shownotestrue
\definecolor{notefg}{RGB}{105,35,140}
\newtcolorbox{notebox}{breakable,enhanced,colback=notefg!5,colframe=notefg!55,
  boxrule=0.5pt,arc=2pt,left=5pt,right=5pt,top=3pt,bottom=3pt,
  fontupper=\small\color{notefg!85!black}}

\definecolor{mred}{RGB}{200,30,30}
\definecolor{agreen}{RGB}{20,140,60}
\definecolor{lgray}{RGB}{165,165,165}

\definecolor{linkblue}{RGB}{28,66,112}
\hypersetup{
  colorlinks=true,
  linkcolor=linkblue,
  citecolor=linkblue,
  urlcolor=linkblue,
  pdftitle={Settling the Query Complexity of Weighted Stochastic Matching},
  pdfauthor={Mahsa Derakhshan}
}

\allowdisplaybreaks[2]
\setlist[itemize]{leftmargin=*,itemsep=2pt,topsep=4pt}
\setlist[enumerate]{leftmargin=*,itemsep=2pt,topsep=4pt}

\newtheorem{theorem}{Theorem}[section]
\newaliascnt{lemma}{theorem}
\newtheorem{lemma}[lemma]{Lemma}
\aliascntresetthe{lemma}
\newaliascnt{proposition}{theorem}

\aliascntresetthe{proposition}
\newaliascnt{corollary}{theorem}

\aliascntresetthe{corollary}
\theoremstyle{definition}
\newaliascnt{definition}{theorem}

\aliascntresetthe{definition}
\newaliascnt{claim}{theorem}
\newtheorem{claim}[claim]{Claim}
\aliascntresetthe{claim}
\theoremstyle{definition}
\newaliascnt{example}{theorem}
\newtheorem{example}[example]{Example}
\aliascntresetthe{example}
\theoremstyle{remark}
\newaliascnt{remark}{theorem}
\newtheorem{remark}[remark]{Remark}
\aliascntresetthe{remark}

\crefname{theorem}{Theorem}{Theorems}
\Crefname{theorem}{Theorem}{Theorems}
\crefname{lemma}{Lemma}{Lemmas}
\Crefname{lemma}{Lemma}{Lemmas}
\crefname{proposition}{Proposition}{Propositions}
\Crefname{proposition}{Proposition}{Propositions}
\crefname{corollary}{Corollary}{Corollaries}
\Crefname{corollary}{Corollary}{Corollaries}
\crefname{definition}{Definition}{Definitions}
\Crefname{definition}{Definition}{Definitions}
\crefname{remark}{Remark}{Remarks}
\crefname{claim}{Claim}{Claims}
\Crefname{claim}{Claim}{Claims}
\crefname{example}{Example}{Examples}
\Crefname{example}{Example}{Examples}
\crefname{section}{Section}{Sections}
\Crefname{section}{Section}{Sections}
\crefname{subsection}{Section}{Sections}
\Crefname{subsection}{Section}{Sections}
\crefname{figure}{Figure}{Figures}
\crefname{table}{Table}{Tables}
\Crefname{remark}{Remark}{Remarks}

\DeclareMathOperator{\Var}{Var}
\DeclareMathOperator{\Cov}{Cov}
\DeclareMathOperator{\dist}{dist}
\DeclareMathOperator{\Law}{Law}
\newcommand{\E}{\mathbb E}

\newcommand{\one}{\mathbf 1}
\newcommand{\ind}[1]{\one_{\{#1\}}}
\newcommand{\OPT}{\mathsf{OPT}}
\newcommand{\MWM}{\mathsf{MWM}}
\newcommand{\Ccal}{\mathcal C}
\newcommand{\Lcal}{\mathcal L}
\newcommand{\eps}{\varepsilon}
\newcommand{\Emid}{E_{\mathrm{mid}}}
\numberwithin{equation}{section}

\title{{Settling the Query Complexity of Weighted Stochastic Matching}}

\author{Mahsa Derakhshan, Andisheh Ghasemi, Tao Yu\\
Khoury College of Computer Sciences, Northeastern University}
\date{}

\begin{document}

\maketitle

\tikzset{
  vtx/.style={circle,fill=black,inner sep=1.3pt},
  vlab/.style={font=\scriptsize,inner sep=1pt},
  rededge/.style={mred,line width=1.5pt},
  greenedge/.style={agreen,line width=1.5pt,dashed},
  commonedge/.style={black,line width=1.3pt,double,double distance=0.9pt},
  otheredge/.style={lgray,line width=0.6pt},
  deledge/.style={lgray,line width=1.1pt,densely dotted},
  matchedge/.style={black,line width=1.8pt},
  Fpedge/.style={blue!70!black,line width=1.2pt,dashed},
  box/.style={draw,rounded corners=2pt,align=center,inner sep=4pt,font=\small},
  arr/.style={-{Stealth[length=2.2mm]},thick},
}
\begin{abstract}
Suppose each edge $e$ of a known edge-weighted graph is present
independently with a known probability $p_e$, and we learn whether an
edge is present only by querying it. We must fix the set of queried
edges in advance. How many queries per vertex suffice for the realized
queried edges to contain a matching whose expected weight is a
$(1-\eps)$ fraction of the expected optimum of the realized graph?

Writing $p=\min_e p_e$, any constant approximation requires
$\Omega(1/p)$ queries per vertex. Previous work achieved either this
budget or near-optimal accuracy, but not both: with $O(1/p)$ queries per
vertex the best known ratio was $0.68$, while
$(1-\eps)$-approximations required $(1/p)^{O_\eps(1)}$ queries for
unweighted graphs and a number exponential in $1/p$ for weighted graphs.

We show that for every fixed $\eps > 0$, querying the union of $O_\eps(1/p)$
maximum-weight matchings of independently sampled realizations gives a
$(1-\eps)$-approximation. This holds on general graphs with arbitrary nonnegative
weights and nonuniform probabilities. Since $\Omega(1/p)$ queries per vertex are
necessary for any constant approximation, this settles the dependence of the query
complexity on $p$: a near-optimal approximation costs only a constant factor,
depending on $\eps$, more queries per vertex than any constant approximation. The
result is new even for unweighted graphs, where it improves the previous best
bound of $(1/p)^{O_\eps(1)}$ queries per vertex to $O_\eps(1/p)$. 
The key idea is to classify edges by the probability that the
optimum uses an edge given that it is realized. Together with a
covariance bound that charges correlations to short paths of realized
edges, this makes $p$ enter the analysis only through the number of
sampled matchings.
\end{abstract}
\section{Introduction}
\label{sec:introduction}

Suppose an edge-weighted graph $G=(V,E)$, with nonnegative weights
$w_e$, is known, but each edge $e$ is
present only with probability $p_e$, independently of all other edges,
and the only way to learn whether it is present is to query it. Every
query is costly, so we must decide in advance, without seeing any
outcome, which edges to query. How many queries per vertex are needed to
recover a matching whose weight is nearly that of the best matching in
the realized graph?

Formally, let $\mathcal G$ denote the random realization of $G$. For a
graph $H$, let $\MWM(H)$ denote a maximum-weight matching of $H$, and for
a matching $M$ let $w(M)=\sum_{e\in M}w_e$. An
algorithm chooses a subgraph $Q\subseteq G$ \emph{non-adaptively}, before
observing $\mathcal G$, and then computes a maximum-weight matching
$\MWM(\mathcal Q)$ among
the queried edges that turned out to be realized, $\mathcal Q := Q\cap\mathcal G$. Its
approximation ratio is
\[
  \frac{\E\bigl[w(\MWM(\mathcal Q))\bigr]}
       {\E\bigl[w(\MWM(\mathcal G))\bigr]},
\]
and its cost is the maximum degree $\Delta(Q)$, the largest number of
queries made at any single vertex. The goal is a degree bound that
depends only on the accuracy and on $p=\min_e p_e$, and not on the size
of the graph. This model was introduced by Blum et
al.~\cite{DBLP:conf/sigecom/BlumDHPSS15}, motivated by kidney exchange,
where an edge corresponds to a compatibility test between a donor and a
patient, and each patient can undergo only a few tests. Beyond this
application, the problem asks a basic question about optimization over
random graphs: what fraction of a random graph must be inspected before
its optimal matching can be reconstructed, and can this fraction be
independent of $|V|$?

\paragraph{The $1/p$ barrier and two regimes.}
A simple lower bound limits what is possible. A vertex whose incident
edges all have probability $p$ needs about $1/p$ queries before it
expects a single realized edge, and Assadi, Khanna, and
Li~\cite{DBLP:journals/teco/AssadiKL19} showed that $\Omega(1/p)$ queries
per vertex are necessary for any constant approximation. For a
$(1-\eps)$-approximation, $\Omega(p^{-1}\log(1/\eps))$ queries are
required even for unweighted graphs. 
The natural target is therefore a degree of $O_\eps(1/p)$: linear in
$1/p$, with a factor depending only on $\eps$.

Previous work achieves either the optimal degree or a near-optimal
ratio, but not both (\Cref{tab:prior}). With degree $O(1/p)$, the best
known guarantees are constant factors: Derakhshan and
Saneian~\cite{DBLP:conf/icalp/DerakhshanS25} obtain a $0.68$-approximation
for weighted graphs, which also improves on the long-standing $2/3$ ratio
for unweighted graphs~\cite{DBLP:conf/soda/AssadiB19}. Near-optimal
ratios have required much larger degrees. For unweighted graphs, a
$(1-\eps)$-approximation was first obtained with degree quasipolynomial in
$1/p$~\cite{DBLP:conf/stoc/BehnezhadDH20}, and Azarmehr, Behnezhad,
Ghafari, and Rubinfeld~\cite{DBLP:conf/stoc/AzarmehrBGR25} reduced it to
$(1/p)^{O_\eps(1)}$. For weighted graphs, Behnezhad and
Derakhshan~\cite{DBLP:conf/focs/BehnezhadD20} showed that a
$(1-\eps)$-approximation is possible with a degree independent of the
graph, but their bound is exponential in $1/p$. The question that
remains is whether the two regimes can be combined.

\begin{tcolorbox}[colback=gray!10, colframe=gray!50, boxrule=0.5pt,
                  arc=2pt, left=8pt, right=8pt, top=6pt, bottom=6pt]
\emph{Does every graph, possibly edge-weighted, admit a non-adaptive query
set of maximum degree $O_\eps(1/p)$ that yields a
$(1-\eps)$-approximation?}
\end{tcolorbox}

\begin{table}[t]
\centering
\small
\begin{tabular}{@{}lccc@{}}
\toprule
Result & Weights & Approximation & Maximum degree \\
\midrule
Assadi--Khanna--Li~\cite{DBLP:journals/teco/AssadiKL19}
  & any & constant (lower bound) & $\Omega(1/p)$ \\
\midrule
Derakhshan--Saneian~\cite{DBLP:conf/icalp/DerakhshanS25}
  & weighted & $0.68$ & $O(1/p)$ \\
Behnezhad et al.~\cite{DBLP:conf/stoc/BehnezhadDH20}
  & unweighted & $1-\eps$ & $(1/p)^{\mathrm{polylog}(1/p)}$ \\
Azarmehr et al.~\cite{DBLP:conf/stoc/AzarmehrBGR25}
  & unweighted & $1-\eps$ & $(1/p)^{O_\eps(1)}$ \\
Behnezhad--Derakhshan~\cite{DBLP:conf/focs/BehnezhadD20}
  & weighted & $1-\eps$ & exponential in $1/p$ \\
\midrule
This work (\Cref{thm:main})
  & weighted & $1-\eps$ & $O_\eps(1/p)$ \\
\bottomrule
\end{tabular}
\caption{Non-adaptive stochastic matching: the results most relevant to
the dependence of the degree on $p$. All degree bounds are independent
of the size of the graph. A broader discussion appears in
\Cref{sec:related}.}
\label{tab:prior}
\end{table}

\subsection{Our Result}

We answer this question affirmatively, and we do so for an algorithm that is
already well known. Behnezhad, Farhadi, Hajiaghayi, and Reyhani~\cite{DBLP:conf/soda/BehnezhadFHR19}
proposed \Cref{alg:main}. The algorithm draws $r$ realizations of the random graph
on its own, independently of the actual realization $\mathcal{G}$, and queries the
union of their maximum-weight matchings. Since this union consists of $r$
matchings, every vertex has at most $r$ queried edges.

\begin{theorem}\label{thm:main}
For every $\eps \in (0,1)$ there is a constant $C_\eps > 0$ such that the following
holds. Let $G = (V,E)$ be a graph with nonnegative edge weights $w_e$ and
realization probabilities $p_e \in (0,1]$, and let $p = \min_e p_e$. Running
\Cref{alg:main} on $G$ with $r = \lceil C_\eps / p \rceil$ gives $\Delta(Q) \le r$ and
\[
  \E\big[w(\MWM(\mathcal{Q}))\big] \;\ge\; (1-\eps)\,\E\big[w(\MWM(\mathcal{G}))\big].
\]
\end{theorem}

\begin{algorithm}[h]
\caption{Union of sampled maximum-weight matchings}\label{alg:main}
\textbf{Input:} a graph $G=(V,E)$ with weights $w_e \ge 0$ and realization
probabilities $p_e \in (0,1]$; an integer $r \ge 1$.
\begin{algorithmic}[1]
\For{$j = 1, \dots, r$}
  \State Draw $G_j$ by including each edge $e \in E$ independently with probability $p_e$.
  \State $M_j \gets \MWM(G_j)$, computed with a fixed tie-breaking rule.
\EndFor
\State Query every edge of $Q = \bigcup_{j=1}^r M_j$.
\State \Return $\MWM(\mathcal{Q})$, where $\mathcal{Q} = Q \cap \mathcal{G}$.
\end{algorithmic}
\end{algorithm}

For every fixed $\eps$, \Cref{thm:main} matches the $\Omega(1/p)$ lower
bound up to a constant factor, so the dependence of the query complexity
on $p$ is asymptotically optimal. For weighted graphs, it improves the
degree of a $(1-\eps)$-approximation from exponential in
$1/p$~\cite{DBLP:conf/focs/BehnezhadD20} to linear, and it raises the
best ratio achievable with $O(1/p)$ queries per vertex from
$0.68$~\cite{DBLP:conf/icalp/DerakhshanS25} to $1-\eps$. The theorem is
new even for unweighted graphs, where the best previous degree for a
$(1-\eps)$-approximation was
$(1/p)^{O_\eps(1)}$~\cite{DBLP:conf/stoc/AzarmehrBGR25}.

Several features of the statement are worth noting. The guarantee
depends on neither $|V|$ nor the range of the weights, so a single rare
edge of very large weight is handled like any other edge. The query set
is computed in polynomial time, since it requires only sampling and
maximum-weight matching computations; the more involved constructions
described below appear only in the analysis.

For stochastic vertex
cover, van den Brand et al.~\cite{DBLP:conf/stoc/BrandGPPSSSV26} recently
obtained a $(1+\eps)$-approximation with $O_\eps(|V|/p)$ queries, matching
the corresponding lower bound. For both problems, linear dependence on
$1/p$ is therefore achievable at near-optimal accuracy, although the
techniques are unrelated.
\section{Technical Overview and Related Work}
\label{sec:overview}

The algorithm used to construct $Q$ is simple: we draw $r$ independent
realizations and let $Q$ be the union of their maximum-weight matchings.
The challenge is to prove that $\mathcal Q$, the set of queried and
realized edges, contains a near-optimal matching when $r=O_\eps(1/p)$.
We first describe the framework and our main new observations, and then
outline the proof in the order in which its parts are proved.

\subsection{The Crucial/Non-Crucial Framework}

Our analysis follows the crucial/non-crucial framework used in earlier
work~\cite{DBLP:conf/stoc/BehnezhadDH20,DBLP:conf/focs/BehnezhadD20,DBLP:conf/stoc/AzarmehrBGR25,DBLP:conf/icalp/DerakhshanS25}.
Let $\OPT = \MWM(\mathcal{G})$, computed with the same tie-breaking rule as
\Cref{alg:main}, and let $x_e = \Pr(e \in \OPT)$. Since $\OPT$ is a matching,
$\sum_{e\ni v}x_e\le1$ for every vertex $v$, that is, $x$ is a
fractional matching. The ratio
\[
 \frac{x_e}{p_e}=\Pr(e\in\OPT\mid e\in\mathcal G)
\]
is the probability that the optimum uses $e$ given that $e$ is realized.
Edges with large $x_e/p_e$ values are called the crucial edges. That is,
edges are crucial if they are likely to join the maximum-weight matching
given that they are realized in $\mathcal G$. Edges with small
$x_e/p_e$ values are called the non-crucial edges. For thresholds $a>b$,
chosen in \Cref{sec:overview-thresholds}, let
\[
 C=\Bigl\{e:\frac{x_e}{p_e}\ge a\Bigr\},
 \qquad
 N=\Bigl\{e:\frac{x_e}{p_e}\le b\Bigr\}.
\]
The thresholds are chosen so that the edges in neither set contribute at
most an $\eps$ fraction of $\E[w(\OPT)]$, and we ignore them.

The algorithm is fixed throughout: it is \Cref{alg:main}, which outputs a
maximum-weight matching of $\mathcal{Q}$. To show that this matching is heavy, the
analysis constructs two random matchings inside $\mathcal{Q}$, one on crucial edges
and one on non-crucial edges, whose union has expected weight
$(1-O(\eps))\E[w(\OPT)]$. The algorithm never computes these matchings, so their
constructions may use the full input distribution and arbitrary computation; we
only need them to exist.

\paragraph{The crucial edges.}

On the crucial edges, we construct a random matching
$M_C\subseteq\mathcal G\cap C$, independent of $Q$. Our goal is for $M_C$
to recover the contribution of all the crucial edges to the expected
optimum:
\[
 \E[w(M_C)]\ge(1-O(\eps))\sum_{e\in C}w_ex_e,
 \qquad
 \Pr(e\in M_C)\le x_e\quad\text{for every } e\in C .
\]

Together with $M_C$, we construct a random set $A$ of \emph{available} vertices, all
unmatched by $M_C$; the matching on the non-crucial edges will use only these
vertices. We need two properties of $A$. First, every vertex is available with
sufficiently large probability, which the upper bound $\Pr(e \in M_C) \le x_e$
provides. Second, the availability of different vertices is only weakly correlated:
for every vertex $u$, the sum of $|\Cov(\mathbf{1}\{u \in A\}, \mathbf{1}\{v \in A\})|$ over all
vertices $v$ is bounded by a quantity depending only on $\eps$. We explain below why
the non-crucial edges need this.

To obtain the second property, we build $M_C$ by a \emph{local computation}: whether
a vertex is matched, and to whom, is decided by inspecting only the realized crucial
edges within a bounded distance of that vertex, together with independent random
bits stored at the vertices in that region. Outcomes at vertices whose inspected
regions are far apart are independent, so a vertex can be correlated only with
vertices that are close to it in the realized crucial graph.

Since each crucial edge has a large $x_e/p_e$ value, it satisfies
$x_e\ge ap_e\ge ap$. It is therefore included in $Q$ with probability
$1-(1-x_e)^r\ge1-e^{-rap}$, which is $1-O(\eps)$ once $r\ge C_\eps/p$.
Since $M_C$ is independent of $Q$, restricting $M_C$ to $Q$ incurs only a
small additional loss.

\paragraph{The non-crucial edges.}
A non-crucial edge may have a small value $x_e$, in which case it is
missing from $Q$ with constant probability, so we cannot recover its
contribution like the crucial edges. 
We instead construct a randomized fractional matching on the edges of
$\mathcal{Q} \cap N$ with both endpoints in $A$, that is, on the non-crucial edges
that were queried, turned out to be realized, and have both endpoints available,
whose expected weight is at least
$(1-O(\eps))\sum_{e\in N}w_ex_e$. This fractional matching has a small
value at each edge, so it can be rounded with negligible loss to a
matching $M_N$. Since $M_N$ uses only available vertices, the union
$(M_C\cap Q)\cup M_N$ is a matching in $\mathcal Q$ of expected
weight $(1-O(\eps))\E[w(\OPT)]$.

The fractional matching is obtained by rescaling $x$. Let $q_e = \Pr(e \in Q)$ and
$\pi_{uv} = \Pr(u, v \in A)$. Each edge $uv \in N$ that is queried, realized, and has
both endpoints available receives the value $x_{uv}/(p_{uv} q_{uv} \pi_{uv})$, and
every other edge receives $0$. Then each edge $e \in N$ has expected value exactly $x_e$. We call the total value
on the edges at a vertex its \emph{load}; the expected load of every vertex is at
most about $1$. In a particular outcome, however, the load of a vertex may exceed $1$. We therefore
scale all values down by a factor $1-O(\eps)$, which leaves room for fluctuations
slightly above the mean. We call a vertex \emph{overloaded} if its load still
exceeds $1$, and set to $0$ the values on all edges at overloaded vertices. We show that the load of each vertex is concentrated around its mean, so few
vertices are overloaded and this step removes only an $O(\eps)$ fraction of the
weight.

This concentration is where the correlations of $A$ enter. The load of a
vertex $v$ is a sum over its non-crucial neighbors $u$, and each term is nonzero
only if $u$ is available. If the availability of many neighbors of $v$ were
positively correlated, these terms would tend to be large together, and the load of
$v$ would have high variance. The weak correlation of $A$ rules this out.

\subsection{Our Key Observation: Thresholds Relative to $p_e$}

The two parts of the framework place opposite demands on how edges are classified.

\textit{The crucial edges must be sparse after realization.}
The matching $M_C$ is built by a local computation on the realized crucial graph
$\mathcal{G} \cap C$, and a vertex can be correlated only with vertices near it in
this graph. For the total correlation of a vertex to depend only on $\eps$, the
number of nearby vertices must depend only on $\eps$. In particular, the realized
crucial graph must have expected degree bounded independently of $p$.

\textit{The non-crucial edges must have small values.}
The fractional value placed on a non-crucial edge $uv$ is
$x_{uv}/(p_{uv} q_{uv} \pi_{uv})$. Rounding this fractional matching loses little
only if all of these values are small, which requires $x_e/p_e$ to be small for every
non-crucial edge. The factor $1/p_e$ is unavoidable: an edge may have small $x_e$
only because $p_e$ is small, while it almost always joins $\OPT$ whenever it is
realized.

\textit{A threshold on $x_e$ cannot meet both demands.}
Previous works~\cite{DBLP:conf/stoc/BehnezhadDH20,DBLP:conf/focs/BehnezhadD20,DBLP:conf/icalp/DerakhshanS25,DBLP:conf/stoc/AzarmehrBGR25} classify edges by a single threshold on $x_e$ that depends
on $p$ but not on the individual $p_e$. For every non-crucial edge to have small
$x_e/p_e$, this threshold must be much smaller than $p$. But then a vertex may have
far more than $1/p$ crucial edges, each realized with probability up to $1$, and the
expected degree of the realized crucial graph is no longer bounded independently
of $p$.

\textit{A threshold on $x_e/p_e$ meets both.}
Non-crucial edges satisfy $x_e/p_e \le b$ by definition. Crucial edges satisfy
$p_e \le x_e/a$, so, since $x$ is a fractional matching, the realized crucial graph
has expected degree
\[
  \sum_{e \ni v,\, e \in C} p_e \;\le\; \frac{1}{a} \sum_{e \ni v} x_e \;\le\; \frac{1}{a}
\]
at every vertex $v$, a constant depending only on $\eps$. Up to factors depending on
$\eps$, this normalization is the only one that works: if we instead threshold $x_e$
multiplied by some edge-dependent factor, the first demand requires the factor to be
$O_\eps(1/p_e)$ and the second requires it to be $\Omega_\eps(1/p_e)$.
\subsection{Local Computation to Reduce Dependence}

Azarmehr, Behnezhad, Ghafari, and Rubinfeld~\cite{DBLP:conf/stoc/AzarmehrBGR25} also built the crucial
matching by a local computation, in the form of a local computation algorithm
(LCA), to control correlations in unweighted graphs. In their construction the
graph on which the LCA runs has degree polynomial in $1/p$, so a vertex can be
correlated with $(1/p)^{O_\eps(1)}$ other vertices, which leads to their bound
$r = (1/p)^{O_\eps(1)}$. Our local algorithm differs in two ways.

\begin{enumerate}
 \item \emph{An edgewise guarantee.} On graphs of bounded maximum degree,
 our LCA includes each edge with almost the same probability as a given
 reference matching. We apply it with the random reference matching
 $\OPT\cap C$, which contains each crucial edge $e$ with probability exactly $x_e$. In
 comparison,~\cite{DBLP:conf/stoc/AzarmehrBGR25} controls the matching
 probability at each vertex. An edgewise guarantee is able to keep the
 expected optimum when edges are weighted, whereas a vertex-wise
 guarantee may fail if heavy edges are not properly kept.
 \item \emph{A $p$-independent correlation bound.} Our LCA is performed
 on the realized crucial graph $\mathcal G\cap C$, whose expected degree
 is at most $1/a$, a constant depending only on $\eps$. We bound
 covariances through short realized paths, which gives a bound on the
 aggregate correlation of any vertex that depends only on $\eps$. This
 $p$-independent bound then allows us to control the variance of the
 load at every vertex for the non-crucial edges, leading to the final
 $O_\eps(1/p)$ bound on the number of samples $r$.
\end{enumerate}
The next three subsections make these steps precise.

\subsection{An Edgewise Local Matching}
\label{sec:overview-local}
\Cref{sec:local} proves the following statement (\Cref{lem:local}). Consider a
random graph whose maximum degree is at most $D$ in every outcome, and any random
matching contained in it, which we call the \emph{reference matching}; the two may
be arbitrarily correlated, and their joint distribution is known. Then there is a
local algorithm whose output matching contains every edge with probability between
$1-\eps$ and $1$ times the probability that the reference matching contains it. The
algorithm decides the output at a vertex by inspecting the graph within a radius
that depends only on $D$ and $\eps$, using random bits stored at the vertices.

The algorithm cannot simply read the reference matching. In our application, the
reference matching is $\OPT \cap C$, which depends on the realization of the entire
graph, and reading it would destroy locality. The algorithm therefore uses only the
\emph{distribution} of the reference matching, through precomputed probabilities.

The algorithm starts from the empty matching and runs a constant number of rounds.
To describe a round, compare the current matching with the reference matching.
Their symmetric difference consists of alternating paths and cycles, and toggling
all of them turns the current matching into the reference matching. These
components may be long, so we cut them into pieces with $O(1/\eps)$ edges: along
each component we delete every $\Theta(1/\eps)$-th reference edge, choosing the
position of the first deletion uniformly at random. Thus each reference edge is
deleted with probability $O(\eps)$. This comparison and the cuts appear only in the
proof; the algorithm uses only their consequence below.

For every candidate exchange, that is, every short alternating path or cycle with
respect to the current matching, we precompute the probability that it is one of
the pieces, given the realized edges and the current matching near it. The algorithm
proposes each candidate independently with a small probability proportional to this
precomputed probability, discards proposals that share a vertex with another
proposal, and keeps each remaining proposal with an extra probability calibrated to
its neighborhood. The calibration ensures that every candidate is selected with
probability exactly $t$ times its precomputed probability, where the multiplier $t$
depends only on $D$ and $\eps$. The selected exchanges are vertex-disjoint and are
performed together.

Because every candidate is selected with probability proportional to its chance of
being a true piece, with the same multiplier $t$ for all candidates, a round has in
expectation the same effect on each edge as performing every true piece with
probability $t$. Consequently, for every edge $e$,
\[
  \Pr(e \in \text{new matching})
  = (1-t)\Pr(e \in \text{current matching})
  + t \Pr(e \in \text{reference matching and not cut}).
\]
Each round therefore shrinks the gap between the probability that $e$ is in the
current matching and the probability that $e$ is in the (cut) reference matching
by a factor $1-t$. After $O_{D,\eps}(1)$ rounds this proves the edgewise bound.

This identity requires every candidate to be selected with probability exactly $t$
times its precomputed probability, including candidates whose exchange removes edges
or decreases the weight: only all pieces together turn the current matching into the
reference matching. An algorithm that performed only improving exchanges would not
reproduce the edge probabilities of the reference matching.

\subsection{Covariance through Realized Paths}

\Cref{sec:covariance} bounds how strongly the outcomes of a local computation at different
vertices can be correlated (\Cref{lem:covariance}). We describe it for the case we use, the
realized crucial graph, whose expected degree is at most $1/a$ at every vertex. The
input to the computation consists of independent random variables of two kinds: for
each edge, the indicator of whether it is realized, and for each vertex, the random
bits that the algorithm stores there. The computation at a vertex $v$ has radius
$R$: it may read the indicator of an edge, or the random bits of a vertex, only after
reaching it from $v$ along at most $R$ realized edges.

Intuitively, if $u$ and $v$ are far apart, the computations at $u$ and $v$ read
disjoint variables and their outcomes are independent. The difficulty is that the
regions they read are themselves random, so we argue by a coupling. Run the
computation at $u$, and form a second input that agrees with the actual input on
every variable this computation read, and is replaced by an independent fresh sample
on all other variables. Since the computation at $u$ chose what to read based only
on what it had already seen, the second input has the same distribution as the
actual one, even given everything seen at $u$. Running the computation at $v$ on the
second input therefore reproduces the joint distribution of the two outcomes, while
running it on an entirely fresh input would make the two outcomes independent.

These two runs at $v$ can differ only if the computation at $v$ reads a variable
that the computation at $u$ also read. That variable lies within distance $R$ of $u$
in the actual realization and within distance $R$ of $v$ in the fresh one, so $u$ and
$v$ are joined by a path of length at most $2R+1$ in the union of two independent
realizations. Hence the covariance of the outcomes at $u$ and $v$ is at most the
probability that such a path exists. In the union of two realizations every vertex
has expected degree at most $2/a$, so summing over short paths gives, for every
vertex $u$,
\[
  \sum_v \big|\Cov(\text{outcome at } u, \text{outcome at } v)\big|
  \;\le\; \sum_{j=0}^{2R+1} \Big(\frac{2}{a}\Big)^j .
\]
The bound depends only on $a$ and the radius $R$, and not on the degrees in the
underlying graph, which can be as large as $1/p$.


\subsection{The Crucial Matching}


The realized crucial graph has expected degree at most $1/a$, but its
maximum degree need not be bounded, whereas the edgewise lemma requires
a bounded maximum degree. \Cref{sec:reference-local} bridges this gap
(\Cref{lem:reference-local}). We delete every realized crucial edge
incident to a vertex whose realized crucial degree exceeds a constant
$D$ depending only on $a$ and $\eps$. Since $p_e\le x_e/a$ on crucial
edges, the deleted edges carry expected weight at most
$O(\eps)\sum_{e\in C}w_ex_e$.

We then run the edgewise local matching on the remaining graph. It needs a
reference matching whose edge probabilities are $x_e$. The natural candidate is
$\OPT \cap C$, but $\OPT$ depends on the realization of the non-crucial edges as well,
whereas $M_C$ must depend only on the realization of the crucial edges, so that it
is independent of the pair consisting of $Q$ and the non-crucial realization. We therefore define the
reference matching through a fresh sample: keep the actual realization of the
crucial edges, resample every other edge independently, compute a maximum-weight
matching of the resulting graph, and keep its crucial edges that survive the
deletion step. The resampled graph has the same distribution as $\mathcal{G}$, so
before deletion this reference matching contains each crucial edge $e$ with
probability exactly $x_e$. As in \Cref{sec:overview-local}, the local algorithm never
computes the reference matching; its distribution is used only to precompute the
probabilities of the candidate exchanges.

After the deletion, the edgewise upper bound still holds, but the lower
bound holds only for the total weight: every crucial edge is in the
output with probability at most $x_e$, and the expected weight of the
output is at least $(1-O(\eps))\sum_{e\in C}w_ex_e$. Testing whether an
endpoint has large degree adds two steps to the radius, so the
covariance bound above applies to the indicators that vertices are
unmatched.

To guarantee that every vertex is available with probability bounded
away from zero, we mark each vertex independently with probability
$\eps$, and obtain $M_C$ by deleting the output edges incident to marked
vertices. We let $A$ be the set of vertices that are unmatched in the
output or marked. Then every vertex in $A$ is unmatched by $M_C$,
$\E[w(M_C)]\ge(1-O(\eps))\sum_{e\in C}w_ex_e$, and
\[
 \Pr(v\in A)\ge\max\Bigl\{\eps,\ 1-\sum_{e\ni v,\ e\in C}x_e\Bigr\},
 \qquad
 \Pr(u,v\in A)\ge\eps^2 .
\]
Let $K$ denote one plus the covariance bound from the previous
subsection. It depends only on $a$ and $\eps$. Since the marking is
independent, for every vertex $u$,
\[
 \sum_v\bigl|\Cov(\ind{u\in A},\ind{v\in A})\bigr|\le K .
\]
Finally, as shown in the framework above, every crucial edge is missing
from $Q$ with probability $O(\eps)$, so
$\E[w(M_C\cap Q)]\ge(1-O(\eps))\sum_{e\in C}w_ex_e$.

\subsection{The Non-Crucial Matching}

Our analysis for the non-crucial edges essentially adopts the framework
of Derakhshan and Saneian~\cite{DBLP:conf/icalp/DerakhshanS25}. Their
Lemma~5.2 gives a reduction: if we can recover the crucial matching with
approximation ratio $\alpha$, while maintaining enough unmatched
probability at each vertex and small correlations between vertices, then
there exists a $(\frac1{2-\alpha}-\eps)$-approximate stochastic matching
algorithm with $O_\eps(1/p)$ queries per vertex. Their analysis
classifies non-crucial edges using a common threshold on $x_e$ that
depends on $p$ but does not adapt to the individual probabilities $p_e$.
Our non-crucial edges are instead defined by $x_e/p_e\le b$, so their
reduction does not apply directly. Nevertheless, we adapt their
construction of the fractional matching to our non-crucial edges
(\Cref{sec:noncrucial}, \Cref{lem:noncrucial}). After proving the
corresponding coordinate and variance bounds, the rest of their argument
follows.

Recall that each edge $uv\in N$ that is queried, realized, and has both
endpoints available receives the value $x_{uv}/(p_{uv}q_{uv}\pi_{uv})$.
The sampling estimate $q_e\ge\min\{1/3,rx_e/3\}$
(\Cref{lem:sampling-properties}), $x_e/p_e\le b$, and
$\pi_{uv}\ge\eps^2$ give
\[
 \frac{x_{uv}}{p_{uv}q_{uv}\pi_{uv}}
 \le
 \max\left\{
   \frac{3b}{\eps^2},
   \frac{3}{rp\,\eps^2}
 \right\},
\]
which is small once $b$ is small and $r=\Theta_\eps(1/p)$.

The variance of the load at a vertex has two parts. The randomness of
$\mathcal Q$, given $A$, contributes a small amount. This uses the
negative association of the indicators $\ind{e\in \mathcal Q}$ at the
vertex (\Cref{lem:sampling-properties}) and the bound above. The
randomness of $A$ contributes at most $O(Kb/\eps^4)$. This uses the
coefficient bound $x_{uv}/\pi_{uv}\le b/\eps^2$ and the covariance bound
$K$ for $A$. Choosing $b$ small relative to $K$ makes both parts small,
and Chebyshev's inequality then shows that each vertex is overloaded
only with small probability.

We scale all values by $1-O(\eps)$ and set to zero the values at
overloaded vertices. This gives a fractional matching with small
coordinates. A one-edge conditioning argument, as
in~\cite{DBLP:conf/icalp/DerakhshanS25}, shows that each edge loses only
a small fraction of its own expected contribution in this step, which is
what makes the argument work for arbitrary weights. Rounding with
\Cref{lem:small-coordinate-rounding} gives a matching $M_N$ on edges of
$\mathcal Q\cap N$ with endpoints in $A$ and
$\E[w(M_N)]\ge(1-O(\eps))\sum_{e\in N}w_ex_e$.

\subsection{Choosing the Thresholds}
\label{sec:overview-thresholds}

The threshold $b$ must be small relative to the covariance bound $K$,
which is itself determined by $a$, so a single threshold cannot serve
both purposes. We therefore fix in advance a decreasing sequence of
$\lceil 10/\eps\rceil+1$ thresholds, each sufficiently small relative to
the covariance bound at the previous one. Consecutive thresholds bound
disjoint bands of values of $x_e/p_e$, so one band carries at most an
$\eps$ fraction of $\E[w(\OPT)]$. We take $a$ and $b$ to be the two
endpoints of this band. This threshold-selection argument follows
Behnezhad, Derakhshan, and
Hajiaghayi~\cite{DBLP:conf/stoc/BehnezhadDH20}. Every threshold depends
only on $\eps$, and choosing $C_\eps$ according to the smallest threshold
satisfies all the sample requirements above. The rapid growth of the
covariance bound as the thresholds decrease is the source of the large
constant $C_\eps$.

\subsection{Putting the Parts Together}

Since every vertex in $A$ is unmatched by $M_C$ and $M_N$ uses only
vertices in $A$, the union $(M_C\cap Q)\cup M_N$ is a matching in
$\mathcal Q$. Its expected weight is at least
\[
 (1-O(\eps))\Bigl(\sum_{e\in C}w_ex_e+\sum_{e\in N}w_ex_e\Bigr)
 \ge(1-O(\eps))\,\E[w(\OPT)],
\]
because the ignored band carries at most an $\eps$ fraction of
$\E[w(\OPT)]$. Since $Q$ is a union of $r$ matchings, $\Delta(Q)\le r$.
Rescaling $\eps$ gives \Cref{thm:main}; the formal proof is in
\Cref{sec:direct-proof}.

\subsection{Preliminaries}
\label{sec:preliminaries}

All graphs are finite, undirected, and simple. For a matching $M$, let
$V(M)$ denote its matched vertices. Recall that $\OPT=\MWM(\mathcal G)$
computed with the tie-breaking rule of \Cref{alg:main}, and write
\begin{equation}
 x_e=\Pr(e\in\OPT),
 \qquad
 W=\sum_e w_ex_e=\E[w(\OPT)].
 \label{eq:opt-marginals}
\end{equation}

For an integer $r$, let $Q$ be the query set of \Cref{alg:main}, and recall
\[
 \mathcal Q=Q\cap\mathcal G.
\]
We use the following two facts from Derakhshan and
Saneian~\cite{DBLP:conf/icalp/DerakhshanS25}. They hold for every $r$ and do not depend on their
crucial/non-crucial threshold.

\begin{lemma}[Sampling properties~\cite{DBLP:conf/icalp/DerakhshanS25}]
\label{lem:sampling-properties}
For every edge $e$,
\begin{equation}
 \Pr(e\in Q)\ge \min\left\{\frac13,\frac{rx_e}{3}\right\}.
 \label{eq:sample-inclusion}
\end{equation}
Moreover, for every vertex $v$, the indicators
$\{\ind{e\in\mathcal Q}:e\ni v\}$ are negatively associated.
\end{lemma}

The first statement is Claim~4.2 and the second is Lemma~7.1 of
\cite{DBLP:conf/icalp/DerakhshanS25}. We also use the following standard consequence of Edmonds's
matching-polytope theorem, in the same form as
\cite[Lemma~5.6]{DBLP:conf/icalp/DerakhshanS25}.

\begin{lemma}[Small-coordinate rounding]
\label{lem:small-coordinate-rounding}
Let $f$ be a fractional matching in a graph and suppose
$0\le f_e\le\kappa$ for every edge. Then the graph induced by the support
of $f$ contains a matching of weight at least
$(1-\kappa)\sum_e w_ef_e$.
\end{lemma}
\subsection{Further Related Work}
\label{sec:related}

\paragraph{Non-adaptive stochastic matching with few queries.}
The query model studied in this paper was introduced by Blum, Dickerson,
Haghtalab, Procaccia, Sandholm, and
Sharma~\cite{DBLP:conf/sigecom/BlumDHPSS15}, motivated by kidney exchange,
where testing whether a donor--patient pair is compatible is costly and
every patient can undergo only a few tests. They showed that a subgraph
whose degree depends only on $p$ and $\eps$ suffices for a
$(1/2-\eps)$-approximation non-adaptively, and for a
$(1-\eps)$-approximation when a bounded number of adaptive rounds is
allowed. Assadi, Khanna, and Li~\cite{DBLP:journals/teco/AssadiKL19}
improved these degree bounds and proved that $\Omega(1/p)$ queries per
vertex are necessary for any constant approximation; in a
follow-up~\cite{DBLP:conf/sigecom/AssadiKL17} they gave the first
non-adaptive algorithm with approximation ratio strictly above $1/2$.
Behnezhad, Farhadi, Hajiaghayi, and
Reyhani~\cite{DBLP:conf/soda/BehnezhadFHR19} showed that the union of
sampled maximum matchings, the algorithm analyzed in this paper, achieves
a $0.6568$-approximation for unweighted graphs with $O(\log(1/p)/p)$
queries per vertex. Assadi and Bernstein~\cite{DBLP:conf/soda/AssadiB19}
obtained a $(2/3-\eps)$-approximation using edge-degree constrained
subgraphs, and Behnezhad, Blum, and
Derakhshan~\cite{DBLP:conf/soda/BehnezhadBD22} improved the ratio to
$0.731$ for bipartite graphs. The ratio $2/3$ cannot be beaten once a
small number of edge realizations are allowed to be correlated (see the
discussion in~\cite{DBLP:conf/icalp/DerakhshanS25}), so improving on it
requires using the independence of the realization. Derakhshan and
Saneian~\cite{DBLP:conf/icalp/DerakhshanS25} gave the first algorithm to
do so with the optimal $O(1/p)$ queries per vertex, achieving a
$0.68$-approximation even for weighted graphs. For near-optimal
approximations, Behnezhad, Derakhshan, and
Hajiaghayi~\cite{DBLP:conf/stoc/BehnezhadDH20} obtained a
$(1-\eps)$-approximation with quasipolynomial dependence on $1/p$, and
Azarmehr, Behnezhad, Ghafari, and
Rubinfeld~\cite{DBLP:conf/stoc/AzarmehrBGR25} reduced it to polynomial.
Our result gives linear dependence on $1/p$, which is optimal
by~\cite{DBLP:journals/teco/AssadiKL19}.

\paragraph{Weighted graphs.}
Yamaguchi and Maehara~\cite{DBLP:conf/soda/YamaguchiM18} studied
stochastic packing integer programs, which include weighted matching,
and gave guarantees whose query bounds depend on the edge weights and
the size of the graph. Behnezhad and
Reyhani~\cite{DBLP:conf/sigecom/BehnezhadR18} obtained an adaptive
$(1-\eps)$-approximation with $O(\eps^{-1}p^{-4/\eps})$ queries per vertex
and a non-adaptive $(1/2-\eps)$-approximation with the same budget.
Behnezhad et al.~\cite{DBLP:conf/soda/BehnezhadFHR19} gave the first
non-adaptive algorithm beating $1/2$ for weighted graphs, a
$0.501$-approximation, and Behnezhad and
Derakhshan~\cite{DBLP:conf/focs/BehnezhadD20} obtained a non-adaptive
$(1-\eps)$-approximation whose degree is independent of the graph size
but depends exponentially on $1/p$. Dughmi, Kalayci, and
Patel~\cite{DBLP:conf/icalp/DughmiKP23} improved the ratio achievable with
$O(1/p)$ queries to $0.536$, and Derakhshan and
Saneian~\cite{DBLP:conf/icalp/DerakhshanS25} improved it further to
$0.68$. Our result closes the gap between these two regimes: it achieves
the near-optimal ratio of~\cite{DBLP:conf/focs/BehnezhadD20} with the
optimal query budget of~\cite{DBLP:conf/icalp/DerakhshanS25}.

\paragraph{Sparsification of other stochastic problems.}
Dughmi, Kalayci, and Patel~\cite{DBLP:conf/icalp/DughmiKP23} initiated a
systematic study of sparsification for general stochastic packing
problems. They gave a generic sparsifier of degree $O(1/p)$ whose
approximation ratio matches the best contention resolution scheme for
the underlying problem, as well as improved sparsifiers for matroids and
matroid intersections. Dughmi, Kalayci, and
Liu~\cite{DBLP:conf/innovations/DughmiKL26} recently extended this program
to knapsack and generalized assignment problems by measuring sparsity
through a scaled feasibility polytope. The closest analogue of our
problem is stochastic minimum vertex cover, introduced by Behnezhad,
Blum, and Derakhshan~\cite{DBLP:conf/soda/BehnezhadBD22}, who gave a
$(2+\eps)$-approximation with $O(n/(\eps^3p))$ queries and an
$\Omega(n/p)$ lower bound for any constant approximation. Derakhshan,
Durvasula, and Haghtalab~\cite{DBLP:conf/stoc/DerakhshanDH23} improved the
ratio to $3/2+\eps$ with $O(n/(\eps p))$ queries, and Derakhshan, Saneian,
and Xun~\cite{DBLP:conf/innovations/DerakhshanSX25} obtained a
$(1+\eps)$-approximation with $O(n\cdot\mathrm{RS}(n)/p)$ queries, where
$\mathrm{RS}(n)$ is the Ruzsa--Szemer\'edi function; their bound is tight
when edge realizations may be mildly correlated. In STOC 2026, van den
Brand et al.~\cite{DBLP:conf/stoc/BrandGPPSSSV26} gave a
$(1+\eps)$-approximation with $O(n/(\eps^5p))$ queries for independent
realizations, matching the lower bound
of~\cite{DBLP:conf/soda/BehnezhadBD22}. Together with our result, this
shows that near-optimal approximations with linear dependence on $1/p$
are possible for both matching and vertex cover, although the two proofs
use very different tools.

\paragraph{Other models.}
In the query-commit model, introduced by Chen, Immorlica, Karlin,
Mahdian, and Rudra~\cite{DBLP:conf/icalp/ChenIKMR09} and studied further
in~\cite{DBLP:journals/algorithmica/BansalGLMNR12,DBLP:conf/soda/GamlathKS19,DBLP:conf/soda/Derakhshan023},
the algorithm probes edges adaptively and must keep every probed edge
that is realized, often subject to per-vertex patience constraints, so
its benchmark and achievable ratios differ from ours. Ahmadian, Cohen,
and Roghani~\cite{DBLP:journals/corr/abs-2605-14195} study a model
motivated by ride-hailing, in which each arriving request must reduce
its realized edges to a fixed budget before a global matching is
computed, and in online stochastic
matching~\cite{DBLP:conf/focs/FeldmanMMM09} vertices arrive from a known
distribution and must be matched irrevocably. Our analysis is also
related to local computation
algorithms~\cite{DBLP:conf/innovations/RubinfeldTVX11,DBLP:conf/soda/AlonRVX12}
and constant-time matching
approximations~\cite{DBLP:conf/focs/NguyenO08,DBLP:conf/stoc/YoshidaYI09}.
Within stochastic matching, Behnezhad, Derakhshan, and
Hajiaghayi~\cite{DBLP:conf/stoc/BehnezhadDH20} used locality to make the
decisions of far-apart vertices independent, and Azarmehr et
al.~\cite{DBLP:conf/stoc/AzarmehrBGR25} bounded correlations through the
in- and out-queries of local algorithms. Our covariance bound
(\Cref{lem:covariance}) instead charges dependence to short paths in the
union of two independent realizations, so it depends on the expected
realized degree rather than on the degree of the base graph.
\section{A Local Matching Algorithm}\label{sec:local}

This section proves the first of our two technical tools. Informally, it
says the following. Let $F$ be a random graph of bounded degree, and let
$B\subseteq F$ be \emph{any} random matching, for example one computed
from global information that a local algorithm cannot see. Then, for every
$h\in(0,1)$, there is a matching $\Lcal(F)$ that
\begin{enumerate}[label=(\roman*)]
  \item reproduces the probability of \emph{every single edge} of $B$ up to
  a factor $1-h$, and never exceeds it; and
  \item is computed by a local algorithm: the output at a vertex depends
  only on the realized graph within a constant radius and on independent
  random bits stored at nearby vertices.
\end{enumerate}
Property~(i) is what we need for arbitrary weights, and property~(ii) is
what \cref{sec:covariance} turns into a covariance bound.

\begin{lemma}[Edge-marginal preservation]\label{lem:local}
Let $H=(V,E)$ be a fixed finite simple graph, let $F$ be a random subgraph of
$H$ whose maximum degree is at most an integer $D\ge1$ in every outcome, and
let $B\subseteq F$ be an arbitrary random matching, which we call the reference matching. Write
$\mu_e=\Pr(e\in B)$. The joint law of $(F,B)$ is known; the edges of $F$
need not be independent. For every $h\in(0,1)$ there is a randomized
algorithm producing a matching $\Lcal(F)\subseteq F$ with
\begin{equation}\label{eq:local-marginal-guarantee}
 (1-h)\mu_e\le\Pr(e\in \Lcal(F))\le \mu_e
 \qquad(e\in E).
\end{equation}
The algorithm uses only $F$ and independent random variables assigned to
vertices (independent of $F$), and it is a local computation of radius
at most $R(D,h)$ in the realized graph, where
\begin{equation}\label{eq:local-parameters}
\begin{gathered}
 L=\lceil 4/h\rceil,\qquad \ell=2L+1,\qquad
 d=4(\ell+1)^4(D+1)^{\ell+2},\qquad
 t=\frac{1}{4(d+1)},\\
 k=\left\lceil t^{-1}\log(2/h)\right\rceil,
 \qquad R(D,h)=k(4\ell+4).
\end{gathered}
\end{equation}
\end{lemma}

Randomness assigned to a vertex is used only after that vertex has been
reached from the starting vertex through at most $R(D,h)$ \emph{present}
edges of $F$, and an edge indicator is read only from an already reached
endpoint. The base graph $H$ and all precomputed conditional probabilities
determined by the known input law are fixed, freely available information.

\subsection{Proof strategy}
For a random matching $M$, we call $\Pr(e\in M)$ the marginal of $e$ in $M$. We start from the empty matching and perform $k$ rounds. Each round moves
\emph{every} edge marginal a fixed fraction $t$ of the way toward
(a slightly thinned copy of) $B$:
\begin{equation}\label{eq:local-round-preview}
 \Pr(e\in M_{\rm new})=(1-t)\,\Pr(e\in M)+t\,\Pr(e\in B'),
\end{equation}
where $B' \subseteq B$ is the thinned reference matching built in Step 2.
After $k\approx t^{-1}\log(1/h)$ rounds the marginals are within a factor
$1-h$ of $\mu_e$. One round consists of four steps, carried out in
\cref{sec:local-compare,sec:local-cut,sec:local-lambda,sec:local-select}:
\begin{enumerate}[label=\arabic*.]
  \item \emph{Compare} the current matching $M$ with $B$; their symmetric
  difference is a union of alternating paths and cycles
  (\cref{fig:symdiff}).
  \item \emph{Cut} these components into short pieces by deleting a few
  edges of $B$ (\cref{fig:path-cut,fig:cycle-cut}).
  \item Since the algorithm cannot see $B$, replace ``this short exchange is
  one of the pieces'' by its conditional probability $\lambda_c$ given
  local information.
  \item \emph{Select} a vertex-disjoint family of short exchanges so that
  each one is selected with probability exactly $t\lambda_c$, and toggle
  them.
\end{enumerate}
Steps~1 and~2 exist only in the analysis; the algorithm itself runs
Steps~3 and~4.

\subsubsection{Step 1: Comparing the current matching with the reference}
\label{sec:local-compare}

Suppose a previously constructed algorithm produces a matching
$M\subseteq F$ (in the first round $M=\varnothing$). \emph{For the analysis
only}, sample $B$ from its conditional law given $F$, independently of the
randomness that generated $M$. This preserves the joint law of $(F,B)$.

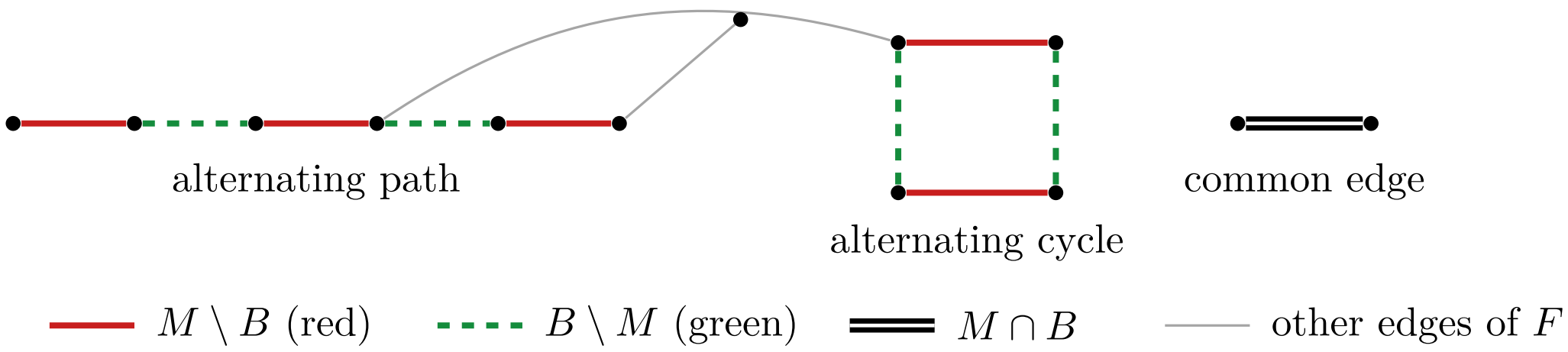
\begin{figure}[t]
\centering
\begin{tikzpicture}[x=1.05cm,y=1cm]
  \foreach \i in {0,...,5} \node[vtx] (p\i) at (\i,0) {};
  \draw[rededge]   (p0)--(p1); \draw[greenedge] (p1)--(p2);
  \draw[rededge]   (p2)--(p3); \draw[greenedge] (p3)--(p4);
  \draw[rededge]   (p4)--(p5);
  \node[font=\small,below=6pt] at (2.5,0) {alternating path};
  \begin{scope}[shift={(7.3,-0.6)}]
    \node[vtx] (c1) at (0,0) {}; \node[vtx] (c2) at (1.3,0) {};
    \node[vtx] (c3) at (1.3,1.3) {}; \node[vtx] (c4) at (0,1.3) {};
    \draw[rededge] (c1)--(c2); \draw[greenedge] (c2)--(c3);
    \draw[rededge] (c3)--(c4); \draw[greenedge] (c4)--(c1);
    \node[font=\small,below=4pt] at (0.65,0) {alternating cycle};
  \end{scope}
  \begin{scope}[shift={(10.1,0)}]
    \node[vtx] (z1) at (0,0) {}; \node[vtx] (z2) at (1.1,0) {};
    \draw[commonedge] (z1)--(z2);
    \node[font=\small,below=6pt] at (0.55,0) {common edge};
  \end{scope}
  \draw[otheredge] (p3) to[bend left=25] (c4);
  \draw[otheredge] (p5) -- (6,0.9);
  \node[vtx] at (6,0.9) {};
  \begin{scope}[shift={(0.3,-1.75)}]
    \draw[rededge] (0,0)--(0.7,0); \node[right,font=\small] at (0.75,0) {$M\setminus B$ (red)};
    \draw[greenedge] (3.2,0)--(3.9,0); \node[right,font=\small] at (3.95,0) {$B\setminus M$ (green)};
    \draw[commonedge] (6.6,0)--(7.3,0); \node[right,font=\small] at (7.35,0) {$M\cap B$};
    \draw[otheredge] (9.2,0)--(9.9,0); \node[right,font=\small] at (9.95,0) {other edges of $F$};
  \end{scope}
\end{tikzpicture}
\caption{The comparison of Step~1. The components of $M\triangle B$ are
alternating paths and cycles. Toggling every component (swapping red and
green) turns $M$ into $B$. Long components would make this exchange
non-local, which is why Step~2 cuts them.}
\label{fig:symdiff}
\end{figure}

Color the edges of $M\setminus B$ \emph{red} and those of $B\setminus M$
\emph{green}. Edges of $M\cap B$ are common and play no role. Since $M$
and $B$ are matchings, every vertex touches at most one red and one green
edge, so every nonempty component of $M\triangle B$ is a simple path or
cycle whose colors alternate (\cref{fig:symdiff}). For a path or cycle $c$,
we write $E(c)$ and $V(c)$ for its edge set and vertex set, and
\emph{toggling} $c$ replaces $M$ by $M\triangle E(c)$. Toggling all
components of $M\triangle B$ turns $M$ into $B$.

\subsubsection{Step 2: Cutting long components into short pieces}
\label{sec:local-cut}

Long components cannot be handled locally, so we cut them by deleting some
green edges, i.e., by discarding some edges of $B$.

\begin{figure}[t]
\centering
\newcommand{\cutrow}[3]{%
  \begin{scope}[shift={(0,#1)}]
    \foreach \i in {0,...,13} \node[vtx] (q\i) at (\i*0.88,0) {};
    \foreach \g in {1,...,7} {
      \pgfmathtruncatemacro{\s}{2*\g-2}\pgfmathtruncatemacro{\e}{2*\g-1}
      \draw[greenedge] (q\s)--(q\e);
    }
    \foreach \g in {1,...,6} {
      \pgfmathtruncatemacro{\s}{2*\g-1}\pgfmathtruncatemacro{\e}{2*\g}
      \draw[rededge] (q\s)--(q\e);
    }
    \foreach \g in {#2} {
      \pgfmathtruncatemacro{\s}{2*\g-2}\pgfmathtruncatemacro{\e}{2*\g-1}
      \draw[white,line width=3pt] (q\s)--(q\e);
      \draw[deledge] (q\s)--(q\e);
      \node[mred,font=\small] at ($(q\s)!0.5!(q\e)+(0,0.03)$) {$\times$};
    }
    \foreach \i in {0,...,13} \node[vtx] at (q\i) {};
    \node[left,font=\small,align=right] at (-0.25,0) {#3};
  \end{scope}}
\begin{tikzpicture}
  \foreach \g in {1,...,7}
    \node[font=\scriptsize,agreen!70!black] at ({(2*\g-1.5)*0.88},0.35) {$g_{\g}$};
  \cutrow{0}{1,4,7}{$j=1$:}
  \cutrow{-0.9}{2,5}{$j=2$:}
  \cutrow{-1.8}{3,6}{$j=0$:}
\end{tikzpicture}
\caption{Cutting an alternating path with $m=7$ green edges and $L=3$.
Each row is one value of the random residue $j$; crossed dotted edges are
deleted. Every green edge is deleted in exactly one of the $L$ rows, hence
with probability $1/L$. Consecutive deletions are $L$ apart, so every
remaining piece has at most $L-1=2$ green edges and therefore at most
$L=3$ red edges.}
\label{fig:path-cut}
\end{figure}
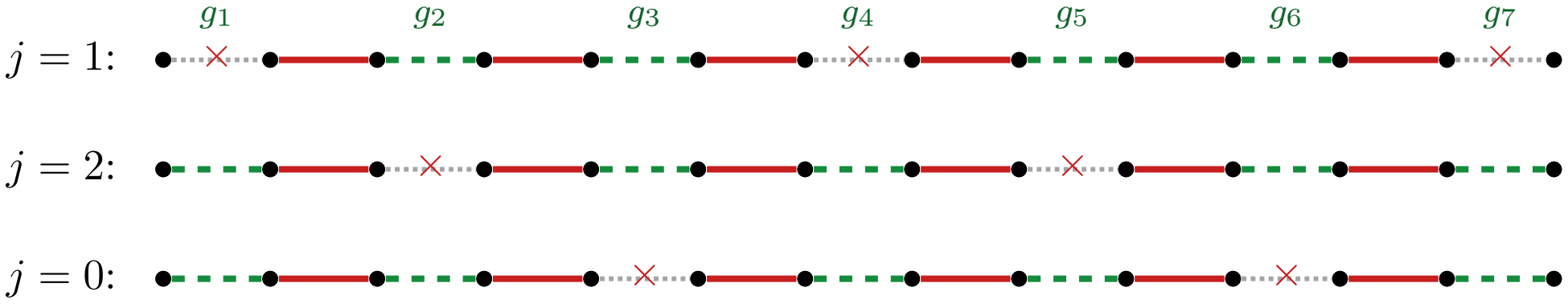

\paragraph{Paths.} Fix a deterministic orientation of the path and number
its green edges $g_1,g_2,\ldots,g_m$ in order. Choose
$j\in\{0,\ldots,L-1\}$ uniformly at random and delete every $g_i$ with
$i\equiv j\pmod L$. \Cref{fig:path-cut} shows all three choices for $L=3$
and $m=7$.

Each green edge is deleted with probability exactly $1/L$. Between two
consecutive deleted green edges, and between an endpoint of the path and
the nearest deletion, there are at most $L-1$ retained green edges. If no
edge is deleted then $m<L$. Since colors alternate, every piece also has at
most $L$ red edges. (A path consisting of a single red edge is covered by
the same description with $m=0$.)

\begin{figure}[t]
\centering
\begin{tikzpicture}
  \def\rad{1.55}
  \foreach \i in {0,...,9} \node[vtx] (y\i) at ({90-36*\i}:\rad) {};
  \foreach \s in {0,...,4} {
    \pgfmathtruncatemacro{\a}{2*\s}\pgfmathtruncatemacro{\b}{2*\s+1}
    \draw[greenedge] (y\a)--(y\b);
    \pgfmathtruncatemacro{\g}{\s+1}
    \node[font=\scriptsize,agreen!70!black] at ({90-36*\a-18}:{\rad+0.38}) {$g_{\g}$};
  }
  \foreach \s in {0,...,4} {
    \pgfmathtruncatemacro{\a}{2*\s+1}\pgfmathtruncatemacro{\b}{mod(2*\s+2,10)}
    \draw[rededge] (y\a)--(y\b);
  }
  \foreach \a/\b in {0/1,6/7} {
    \draw[white,line width=3pt] (y\a)--(y\b);
    \draw[deledge] (y\a)--(y\b);
    \node[mred,font=\small] at ($(y\a)!0.5!(y\b)$) {$\times$};
  }
  \foreach \i in {0,...,9} \node[vtx] at (y\i) {};
  \node[align=left,font=\small,anchor=west] at (2.6,0)
    {$m=5$ green edges, $L=3$.\\[2pt]
     Start at $g_1$; delete offsets $0$ and $3$,\\ i.e.\ $g_1$ and $g_4$.\\[2pt]
     Gaps: $3$ (from $g_1$ to $g_4$) and $2$\\ (wraparound, from $g_4$ to $g_1$).\\[2pt]
     Each green edge is deleted w.p.\ $2/5\le 2/L$.};
\end{tikzpicture}
\caption{Cutting an alternating cycle. The two pieces have green edges
$\{g_2,g_3\}$ and $\{g_5\}$, so each has at most $L-1$ green edges. The
deletion probability can exceed $1/L$ (here $2/5>1/3$) because of the
rounding $\lceil m/L\rceil$, but it is always at most $2/L$.}
\label{fig:cycle-cut}
\end{figure}
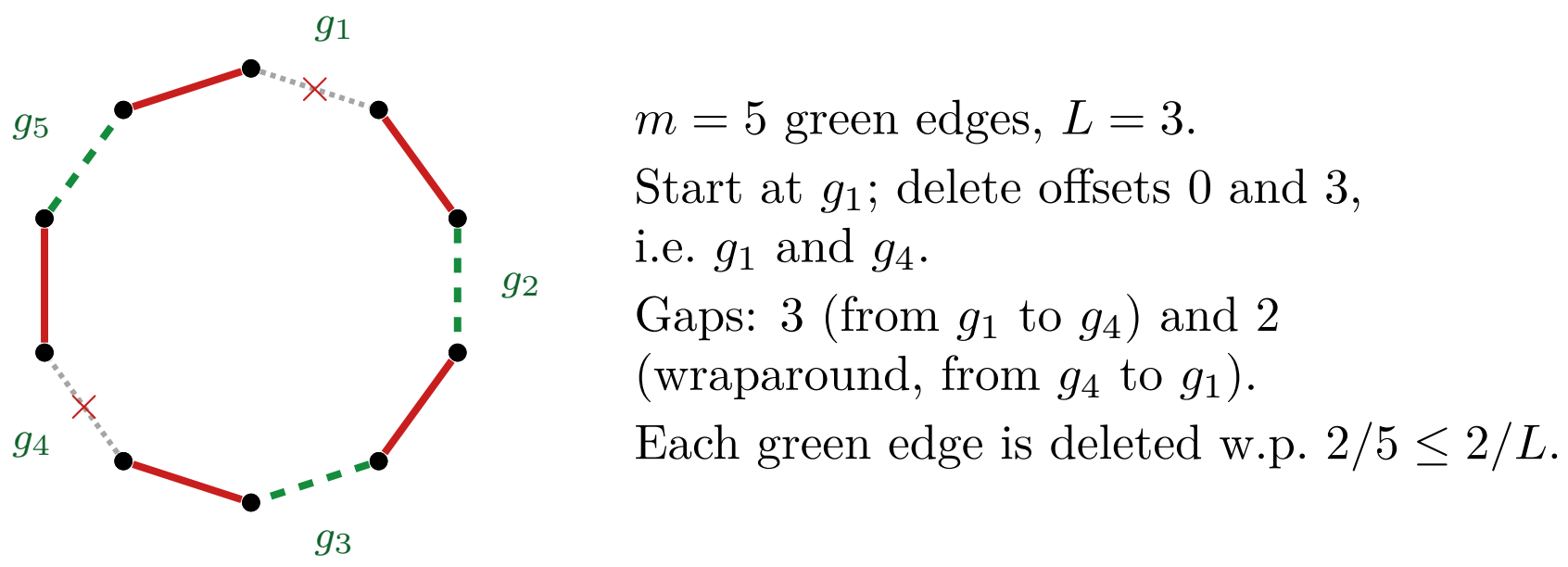

\paragraph{Cycles.} A cycle with $m<L$ green edges is left intact; it has
length $2m<2L$. Otherwise fix an orientation, number the green edges
$g_1,\ldots,g_m$ cyclically in this orientation, choose the starting green
edge uniformly among the $m$ green edges, and delete the green edges at
offsets $0,L,2L,\ldots,L\lfloor (m-1)/L\rfloor$ from the start (indices
cyclic). This makes $\lceil m/L\rceil$ deletions, so by the uniform
rotation each green edge is deleted with probability
\[
 \frac{\lceil m/L\rceil}{m}\le\frac{m/L+1}{m}\le\frac{2}{L}
 \qquad(m\ge L).
\]
The gaps between consecutive deletions are $L$, except the wraparound gap,
which lies between $1$ and $L$. Hence every piece is a path with at most
$L-1$ green edges and at most $L$ red edges (\cref{fig:cycle-cut}).

Let $\mathcal D\subseteq B\setminus M$ be the set of deleted green edges, and let
$B'=B\setminus \mathcal D$. Since only green edges are deleted, $B'$ contains every
edge of $M\cap B$. We collect what Step~2 achieves.

\begin{claim}\label{clm:cutting}
$B'$ is a matching, every component of $M\triangle B'$ is an alternating
path or cycle with at most $2L+1=\ell$ edges, and conditional on
$(F,M,B)$ every edge of $B$ belongs to $B'$ with probability at least
$1-2/L$. Consequently,
\begin{equation}\label{eq:local-reference-marginals}
 (1-2/L)\,\mu_e\le\Pr(e\in B')\le \mu_e
 \qquad(e\in E).
\end{equation}
\end{claim}

\begin{proof}
Throughout, fix $(F,M,B)$; the only remaining randomness is in the cuts,
which are chosen independently for different components. 
$B'$ is a subset of the matching $B$. The components of $M\triangle B'$ are
exactly the pieces described above, and the length bound was shown for
paths and cycles separately.

Let $e\in B$. If $e\in M\cap B$, it is
never deleted. If $e=g_i$ lies on a path, it is deleted iff $j\equiv
i\pmod L$, which has probability $1/L$. If $e=g_i$ lies on a cycle with
$m<L$, it is never deleted. If it lies on a cycle with $m\ge L$, let
$g_{s'}$ be the starting green edge; then $e$ is
deleted iff $i-s'\in\{0,L,\dots,L({\lceil m/L\rceil}-1)\}\pmod m$; these ${\lceil m/L\rceil}$ residues are
distinct, so exactly ${\lceil m/L\rceil}$ of the $m$ equally likely starts delete $e$, and
\[
 \Pr(e\in\mathcal D\mid F,M,B)=\frac{{\lceil m/L\rceil}}{m}
 \le\frac{m/L+1}{m}
 =\frac1L+\frac1m\le\frac2L ,
\]
using $m\ge L$. In all cases,
\begin{equation}\label{eq:retention-conditional}
 \Pr(e\in B'\mid F,M,B)\ge\Bigl(1-\frac2L\Bigr)\ind{e\in B}.
\end{equation}

Since $B'\subseteq B$, we have
$\Pr(e\in B')\le\Pr(e\in B)=\mu_e$. Taking expectations over $(F,M,B)$ in
\eqref{eq:retention-conditional},
\[
 \Pr(e\in B')=\E\bigl[\Pr(e\in B'\mid F,M,B)\bigr]
 \ge\Bigl(1-\frac2L\Bigr)\Pr(e\in B)
 =\Bigl(1-\frac2L\Bigr)\mu_e .
\]
This is \eqref{eq:local-reference-marginals}.
\end{proof}

\begin{claim}\label{clm:toggle}
For every component $c$ of $M\triangle B'$, the set $M\triangle E(c)$ is a
matching.
\end{claim}

\begin{proof}
Let $uv$ be a green edge of $c$ that is added. If $u$ was matched by $M$
via an edge $e'$, then $e'\notin B'$ since $B'$ is a matching containing
$uv$; so $e'$ is red and belongs to the same alternating component $c$, and
it is removed by the toggle. Two added edges cannot share a vertex because
both lie in $B'$.
\end{proof}

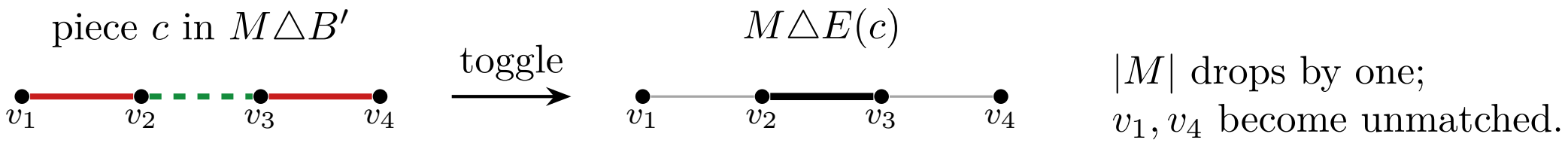
\begin{figure}[t]
\centering
\begin{tikzpicture}[x=1.05cm]
  \foreach \lab/\n/\x in {a/1/0,b/2/1,c/3/2,d/4/3} \node[vtx,label={[vlab]below:$v_{\n}$}] (\lab1) at (\x,0) {};
  \draw[rededge] (a1)--(b1); \draw[greenedge] (b1)--(c1); \draw[rededge] (c1)--(d1);
  \node[font=\small] at (1.5,0.6) {piece $c$ in $M\triangle B'$};
  \draw[arr] (3.6,0)--(4.6,0) node[midway,above,font=\small]{toggle};
  \foreach \lab/\n/\x in {a/1/5.2,b/2/6.2,c/3/7.2,d/4/8.2} \node[vtx,label={[vlab]below:$v_{\n}$}] (\lab2) at (\x,0) {};
  \draw[otheredge] (a2)--(b2); \draw[matchedge] (b2)--(c2); \draw[otheredge] (c2)--(d2);
  \node[font=\small] at (6.7,0.6) {$M\triangle E(c)$};
  \node[font=\small,align=left,anchor=west] at (9.0,0)
    {$|M|$ drops by one;\\ $v_1,v_4$ become unmatched.};
\end{tikzpicture}
\caption{A piece whose two end edges are red. Toggling it replaces the two
matching edges $v_1v_2,v_3v_4$ by the single edge $v_2v_3$. The algorithm
must perform such ``negative'' exchanges with the same probability as
improving ones; otherwise the marginals of $M$ would not move toward those
of $B'$.}
\label{fig:toggle}
\end{figure}

Toggling a piece can \emph{decrease} the size or weight of the matching,
e.g.\ a piece with red edges at both ends (\cref{fig:toggle}). We keep all
such toggles. This is essential: the identity
\eqref{eq:local-round-preview} needs every piece, because only all of
them together transform $M$ into $B'$.

\subsubsection{Step 3: Replacing the unseen reference by conditional probabilities}
\label{sec:local-lambda}

The algorithm cannot see $B$ or the random cuts, so it does not know which
short exchanges are pieces of $M\triangle B'$. It instead considers all
\emph{candidates} and weights each by the probability that it is a piece.

Let $\Ccal$ be the (fixed, finite) family of all simple paths and cycles of
$H$ with between $1$ and $\ell$ edges, with one canonical representative per
edge set. For $c\in\Ccal$ let $\mathcal E_c$ be the event that $c$ is a
component of $M\triangle B'$. A candidate is \emph{feasible} if all its
edges are in $F$ and $M\triangle E(c)$ is a matching. Let $\sigma_c$ record,
for every vertex of $c$, the presence in $F$ of its incident edges and its
current partner in $M$ (or that it is unmatched). This finite local
information determines feasibility; for instance, adding an edge at an
endpoint of $c$ whose partner lies outside $c$ is infeasible, and this is
visible from the partner's identity alone. On feasible configurations put
\[
 \Delta_e(c)=\ind{e\in M\triangle E(c)}-\ind{e\in M}\in\{-1,0,1\},
\]
and put $\Delta_e(c)=0$ otherwise. Each $\Delta_e(c)$ is a function of
$\sigma_c$. Finally, for every value of $\sigma_c$ precompute
\begin{equation}\label{eq:local-conditional}
 \lambda_c(\sigma_c)=\Pr(\mathcal E_c\mid\sigma_c),
\end{equation}
with $\lambda_c=0$ on null events. Since $\mathcal E_c$ implies
feasibility, $\lambda_c>0$ only for feasible candidates whose edges are
present.

\begin{claim}[Tower identity]\label{clm:tower}
For every candidate $c$ and edge $e$,
\begin{equation}\label{eq:local-tower}
 \E[\lambda_c\,\Delta_e(c)]=\E[\ind{\mathcal E_c}\,\Delta_e(c)].
\end{equation}
\end{claim}

\begin{proof}
$\Delta_e(c)$ is $\sigma_c$-measurable, so
$\E[\ind{\mathcal E_c}\Delta_e(c)]=\E[\E[\ind{\mathcal E_c}\mid\sigma_c]\,\Delta_e(c)]$.
\end{proof}

The identity holds for signed increments, and it does not require the
values $\lambda_c$ for different candidates to be jointly consistent.

\subsubsection{Step 4: Selecting disjoint exchanges with a common multiplier}
\label{sec:local-select}

After Step~3, every candidate $c$ carries a number $\lambda_c\in[0,1]$
computed from local information, and we would like to toggle $c$ with
probability $t\lambda_c$ for a common constant $t$. Two requirements must
be met simultaneously.
\begin{enumerate}[label=(R\arabic*)]
  \item\label{req:disjoint} \emph{The toggled candidates must be pairwise
  vertex-disjoint.} A single toggle always yields a matching
  (\cref{clm:toggle}), but two overlapping toggles may not, and their
  effects on the edges would not simply add up.
  \item\label{req:exact} \emph{Every candidate must be selected with
  probability exactly $t\lambda_c$, with the same $t$ for all candidates.}
  This is what makes every edge marginal move by the same fraction $t$ in
  \cref{clm:one-round}.
\end{enumerate}
These requirements are in tension. Toggling every candidate independently
with probability $t\lambda_c$ violates~\ref{req:disjoint}. Discarding the
overlapping ones afterwards restores~\ref{req:disjoint}, but candidates in
crowded neighborhoods are then discarded more often, which
violates~\ref{req:exact}. The procedure below first proposes candidates
with small probabilities, keeps only the proposals that have no
overlapping proposal, and then corrects for the crowding of each
neighborhood with an extra coin.

\paragraph{Conflicts.}
Two distinct candidates \emph{conflict} if their vertex sets intersect.
Call a candidate \emph{present} if all of its edges belong to $F$. By
Step~3, only present candidates can have $\lambda_c>0$; the others will
never be proposed and play no role. The next claim bounds how many present
candidates a candidate can conflict with. This is the only place where the
degree bound $D$ on $F$ is used.

\begin{figure}[t]
\centering
\begin{tikzpicture}[x=1.15cm,y=1cm]
  \foreach \lab/\n/\x in {a/1/0,b/2/1,c/3/2,d/4/3,e/5/4,f/6/5.6,g/7/6.6}
    \node[vtx,label={[vlab]below:$v_{\n}$}] (\lab) at (\x,0) {};
  \draw[otheredge] (a)--(b)--(c)--(d)--(e);
  \draw[otheredge] (f)--(g);
  \draw[blue!70!black,line width=2.2pt,opacity=0.8] (b)--(c)--(d);
  \node[blue!70!black,font=\small] at (2,0.42) {$c$};
  \draw[orange!85!black,line width=2pt] ($(d)+(0,0.18)$)--($(e)+(0,0.18)$);
  \node[orange!85!black,font=\small] at (3.5,0.48) {$z_1$};
  \draw[orange!85!black,line width=2pt] ($(a)+(0,0.18)$)--($(b)+(0,0.18)$);
  \node[orange!85!black,font=\small] at (0.5,0.48) {$z_2$};
  \draw[agreen!70!black,line width=2pt] ($(f)+(0,0.18)$)--($(g)+(0,0.18)$);
  \node[agreen!70!black,font=\small] at (6.1,0.48) {$z_3$};
  \node[font=\small,align=left,anchor=west] at (7.3,0.1)
    {$z_1$ shares $v_4$ and $z_2$ shares $v_2$ with $c$:\\
     both conflict with $c$.\\
     $z_3$ is vertex-disjoint from $c$: no conflict.};
\end{tikzpicture}
\caption{Conflicts between candidates. Candidate $c$ is isolated if it is
proposed and neither $z_1$ nor $z_2$ is proposed; whether $z_3$ is
proposed is irrelevant for $c$.}
\label{fig:conflicts}
\end{figure}
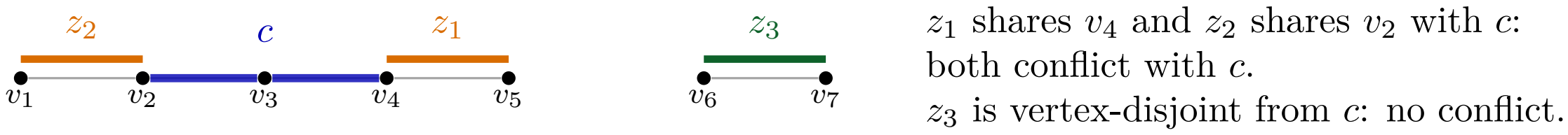

\begin{claim}[Conflict degree]\label{clm:conflict-degree}
In every outcome of $F$, every candidate conflicts with fewer than $d$
present candidates.
\end{claim}

\begin{proof}
A walk of length $j$ in $F$ is a sequence $(w_0,\dots,w_j)$ of vertices
such that consecutive vertices are joined by an edge of $F$. Fix a vertex
$v$. We count walks of length $j$ that pass through $v$. First choose the
position $i\in\{0,\dots,j\}$ with $w_i=v$; there are $j+1$ choices. Then
choose $w_{i+1},\dots,w_j$ one at a time; each is a neighbor in $F$ of the
previous vertex, so there are at most $D$ choices for each. Similarly
choose $w_{i-1},\dots,w_0$ one at a time, with at most $D$ choices each.
These are $j$ choices in total, so there are at most $(j+1)D^j$ walks of
length $j$ through $v$.

A present candidate with $j$ edges that contains $v$ can be traversed as
such a walk: a path from one endpoint to the other, a cycle from any
vertex back to itself. Distinct candidates give distinct walks. Hence the
number of present candidates containing $v$ is at most
\[
 \sum_{j=1}^{\ell}(j+1)D^j
 \le \ell\,(\ell+1)\,D^{\ell}
 \le (\ell+1)^2(D+1)^{\ell}.
\]
A candidate $c$ has at most $\ell+1$ vertices, and every candidate that
conflicts with $c$ contains at least one of them. Therefore $c$ conflicts
with at most
\[
 (\ell+1)\cdot(\ell+1)^2(D+1)^{\ell}=(\ell+1)^3(D+1)^{\ell}
 <4(\ell+1)^4(D+1)^{\ell+2}=d
\]
present candidates.
\end{proof}

\paragraph{The selection procedure.}
For each candidate $c$, let $U_c$ and $U'_c$ be independent uniform random
variables on $[0,1]$, independent across candidates and of everything else
(in particular of $F$, $M$, $B$ and the cuts). Conditional on $(F,M)$, the
local information $\sigma_c$ and hence $\lambda_c=\lambda_c(\sigma_c)$ are
determined for every candidate. Set
\[
 \phi_c=\frac{\lambda_c}{2(d+1)},
 \qquad
 P_c=\prod_{z\text{ conflicts with }c}(1-\phi_z),
\]
where the product ranges over all candidates conflicting with $c$; factors
with $\phi_z=0$ equal one. The procedure has three stages.
\begin{enumerate}[label=(\alph*)]
  \item \emph{Propose.} Candidate $c$ is \emph{proposed} if
  $U_c<\phi_c$.
  \item \emph{Isolate.} A proposed candidate is \emph{isolated} if no
  candidate conflicting with it is proposed.
  \item \emph{Correct.} An isolated candidate is \emph{kept} if
  $U'_c<1/(2P_c)$.
\end{enumerate}
Let $\mathcal S$ be the set of kept candidates. The quantity $P_c$ is
precisely the probability that no candidate conflicting with $c$ is
proposed, so stage~(c) compensates for how crowded the neighborhood of
$c$ is (\cref{fig:conflicts}).

\begin{claim}\label{clm:selection}
Conditional on $(F,M)$:
\begin{enumerate}[label=(\roman*)]
  \item $1/2<P_c\le1$ for every candidate $c$, so stage~(c) is
  well defined;
  \item $\mathcal S$ is pairwise vertex-disjoint;
  \item for every candidate $c$,
  \begin{equation}\label{eq:local-exact-selection}
   \Pr(c\in\mathcal S\mid F,M)=t\,\lambda_c ;
  \end{equation}
  \item $\mathcal S$ is independent of $(B,\text{cuts})$.
\end{enumerate}
\end{claim}

\begin{proof}
Throughout, condition on $(F,M)$, so that all $\lambda_z$, $\phi_z$ and
$P_z$ are fixed numbers.

\emph{(i)} For numbers $\phi_1,\dots,\phi_n\in[0,1]$ we have
$\prod_{i}(1-\phi_i)\ge1-\sum_i \phi_i$, by induction on $n$: if the
inequality holds for $n-1$ numbers, then
\[
 \prod_{i=1}^{n}(1-\phi_i)
 \ge\Bigl(1-\sum_{i<n}\phi_i\Bigr)(1-\phi_n)
 =1-\sum_{i\le n}\phi_i+\phi_n\sum_{i<n}\phi_i
 \ge1-\sum_{i\le n}\phi_i .
\]
(If $1-\sum_{i<n}\phi_i<0$ the inequality is trivial, since the left side is
nonnegative.) In $P_c$, only factors with $\phi_z>0$ differ from one,
and these come from present candidates, of which there are fewer than $d$
by \cref{clm:conflict-degree}. Each satisfies
$\phi_z\le1/(2(d+1))$ because $\lambda_z\le1$. Hence
\[
 P_c\ \ge\ 1-\sum_{z\text{ conflicts with }c}\phi_z
 \ \ge\ 1-\frac{d}{2(d+1)}\ >\ \frac12 .
\]
Clearly $P_c\le1$. Thus $1/(2P_c)\in[1/2,1)$ is a valid probability.

\emph{(ii)} A kept candidate is isolated, so no candidate conflicting with
it is proposed, and in particular none is kept. Thus no two kept
candidates conflict, i.e., they are pairwise vertex-disjoint.

\emph{(iii)} By definition,
\[
 \{c\in\mathcal S\}
 =\{U_c<\phi_c\}\cap
  \bigcap_{z\text{ conflicts with }c}\{U_z\ge\phi_z\}\cap
  \{U'_c<1/(2P_c)\}.
\]
A candidate does not conflict with itself, so these events involve the
distinct variables $U_c$, $(U_z)_{z\text{ conflicts with }c}$, and $U'_c$,
which are independent. Hence
\[
 \Pr(c\in\mathcal S\mid F,M)
 =\phi_c\cdot\prod_{z\text{ conflicts with }c}(1-\phi_z)\cdot\frac1{2P_c}
 =\phi_c\cdot P_c\cdot\frac1{2P_c}
 =\frac{\phi_c}{2}
 =\frac{\lambda_c}{4(d+1)}
 =t\lambda_c .
\]
If $\lambda_c=0$, both sides are zero, since $c$ is never proposed.

\emph{(iv)} Given $(F,M)$, the set $\mathcal S$ is a function of the
variables $(U_z,U'_z)_z$, which are independent of $B$ and of the cuts.
\end{proof}

Part~(iii) is the point of the construction: the crowding factor $P_c$
cancels, so the multiplier $t$ is the same for every candidate,
however crowded its neighborhood, and whether its exchange increases or
decreases the weight of the matching. Part~(iv) is used in
\cref{clm:one-round} to combine~\eqref{eq:local-exact-selection} with the
tower identity~\eqref{eq:local-tower}. The price of making all proposal
probabilities small enough to guarantee $P_c>1/2$ is that $t=1/(4(d+1))$
is tiny, so many rounds are needed; this is one source of the large
constants.

\subsubsection{One round moves every marginal toward the reference}
\label{sec:local-one-round}

We now combine Steps~3 and~4. The algorithm toggles all kept candidates
simultaneously:
\[
 M_{\rm new}=M\ \triangle\bigcup_{c\in\mathcal S}E(c).
\]
We show that $M_{\rm new}$ is a matching, and that in expectation every
edge moves a fraction $t$ of the way from its current marginal toward its
marginal in $B'$. The argument compares the real algorithm with an
\emph{ideal} one that could see $B'$ and would toggle each true piece of
$M\triangle B'$ with probability $t$. The two algorithms make different
choices in any single run, but we show that they have the same expected
effect on every edge.

\begin{claim}[Simultaneous toggles]\label{clm:simultaneous}
$M_{\rm new}$ is a matching, and for every edge $e$,
\begin{equation}\label{eq:local-bookkeeping}
 \ind{e\in M_{\rm new}}
 =\ind{e\in M}+\sum_{c\in\Ccal}\ind{c\in\mathcal S}\,\Delta_e(c).
\end{equation}
\end{claim}

\begin{proof}
Every kept candidate $c$ was proposed, so $\lambda_c>0$, and by Step~3 it
is feasible: $M\triangle E(c)$ is a matching. By
\cref{clm:selection}(ii), the kept candidates are pairwise
vertex-disjoint.

\emph{Matching.} Fix a vertex $v$. Toggling a candidate $c$ changes only
edges of $E(c)$, and all such edges have both endpoints in $V(c)$. Hence
the edges at $v$ are changed by at most one kept candidate, namely the
one containing $v$ if it exists. If no kept candidate contains $v$, the
edges of $M_{\rm new}$ at $v$ are those of $M$, so there is at most one.
If $v\in V(c)$ for a kept $c$, the edges of $M_{\rm new}$ at $v$ are the
edges of $M\triangle E(c)$ at $v$, of which there is at most one by
feasibility of $c$. Thus every vertex has degree at most one in
$M_{\rm new}$.

\emph{Bookkeeping.} Fix an edge $e$. Recall that $\Delta_e(c)$ is the
change in the membership of $e$ caused by toggling $c$ alone: it is $+1$
if $e\in E(c)\setminus M$, $-1$ if $e\in E(c)\cap M$, and $0$ if
$e\notin E(c)$. Since kept candidates are vertex-disjoint, at most one of
them contains $e$. If none does, $e$ is unchanged and every term of the
sum in~\eqref{eq:local-bookkeeping} vanishes. If exactly one kept
candidate $c$ contains $e$, then $e$ is toggled once, its membership
changes by $\Delta_e(c)$, and this is the only nonzero term of the sum.
In both cases~\eqref{eq:local-bookkeeping} holds.
\end{proof}

The next claim records that the true pieces, if one could see them,
would transform $M$ exactly into $B'$.

\begin{claim}[The pieces transform $M$ into $B'$]\label{clm:pieces-sum}
In every outcome, for every edge $e$,
\begin{equation}\label{eq:local-pieces-sum}
 \sum_{c\in\Ccal}\ind{\mathcal E_c}\,\Delta_e(c)=\ind{e\in B'}-\ind{e\in M}.
\end{equation}
\end{claim}

\begin{proof}
The candidates $c$ for which $\mathcal E_c$ holds are exactly the
components of $M\triangle B'$, and these components are pairwise
edge-disjoint. Fix an edge $e$.

If $e\in M\triangle B'$, then $e$ lies on exactly one component $c$. If
$e\in M\setminus B'$, then $e$ is red, toggling $c$ removes it, and
$\Delta_e(c)=-1=\ind{e\in B'}-\ind{e\in M}$. If $e\in B'\setminus M$,
then $e$ is green, toggling $c$ adds it, and
$\Delta_e(c)=+1=\ind{e\in B'}-\ind{e\in M}$. All other terms vanish
because $e\notin E(c')$ for every other component $c'$.

If $e\notin M\triangle B'$, then $e$ lies on no component, so the left
side is $0$; and $e$ is either in both $M$ and $B'$ or in neither, so the
right side is $0$ as well.
\end{proof}

\begin{claim}[One round]\label{clm:one-round}
For every edge $e$,
\begin{equation}\label{eq:local-interpolation}
 \Pr(e\in M_{\rm new})=(1-t)\,\Pr(e\in M)+t\,\Pr(e\in B').
\end{equation}
\end{claim}

\begin{proof}
Fix an edge $e$. Taking expectations in~\eqref{eq:local-bookkeeping},
\begin{equation}\label{eq:local-one-round-start}
 \Pr(e\in M_{\rm new})
 =\Pr(e\in M)+\sum_{c\in\Ccal}\E\bigl[\ind{c\in\mathcal S}\,\Delta_e(c)\bigr].
\end{equation}
The family $\Ccal$ is finite, so expectation and sum may be exchanged. We
evaluate each term in two steps.

\emph{From the selection to $\lambda_c$.} The increment $\Delta_e(c)$ is a
function of $\sigma_c$, which is determined by $(F,M)$. By
\cref{clm:selection}(iii) and~(iv), conditional on $(F,M)$ the event
$\{c\in\mathcal S\}$ has probability $t\lambda_c$ and is independent of
$B$ and of the cuts. Conditioning on $(F,M)$ and pulling out the
$(F,M)$-measurable factor $\Delta_e(c)$,
\[
 \E\bigl[\ind{c\in\mathcal S}\,\Delta_e(c)\bigr]
 =\E\bigl[\Pr(c\in\mathcal S\mid F,M)\,\Delta_e(c)\bigr]
 =t\,\E\bigl[\lambda_c\,\Delta_e(c)\bigr].
\]
This is the expected effect of the real algorithm, which toggles $c$
with probability $t\lambda_c$.

\emph{From $\lambda_c$ to the true pieces.} By the tower
identity~\eqref{eq:local-tower},
\[
 t\,\E\bigl[\lambda_c\,\Delta_e(c)\bigr]
 =t\,\E\bigl[\ind{\mathcal E_c}\,\Delta_e(c)\bigr].
\]
This is the expected effect of the ideal algorithm, which toggles $c$
with probability $t$ if $c$ is a true piece and never otherwise.

Substituting into~\eqref{eq:local-one-round-start}, exchanging sum and
expectation again, and applying~\eqref{eq:local-pieces-sum},
\begin{align*}
 \Pr(e\in M_{\rm new})
 &=\Pr(e\in M)+t\,\E\Bigl[\sum_{c\in\Ccal}\ind{\mathcal E_c}\,\Delta_e(c)\Bigr]\\
 &=\Pr(e\in M)+t\,\E\bigl[\ind{e\in B'}-\ind{e\in M}\bigr]\\
 &=\Pr(e\in M)+t\bigl(\Pr(e\in B')-\Pr(e\in M)\bigr)\\
 &=(1-t)\,\Pr(e\in M)+t\,\Pr(e\in B').
 \qedhere
\end{align*}
\end{proof}

\paragraph{Remarks.}
Equation~\eqref{eq:local-interpolation} is an exact identity for every
single edge, not an inequality for the total weight or cardinality.
Three features of the construction are essential for it.
\begin{itemize}
  \item \emph{The multiplier $t$ is common to all candidates.} If some
  candidate were selected with a smaller multiplier $t'_c<t$, its term would
  contribute $t'_c\E[\ind{\mathcal E_c}\Delta_e(c)]$ instead, and the sum in
  \eqref{eq:local-pieces-sum} would no longer collapse to
  $\ind{e\in B'}-\ind{e\in M}$.
  \item \emph{Exchanges that decrease the weight are kept.}
  \Cref{clm:pieces-sum} needs all components of $M\triangle B'$,
  including those whose toggle removes more weight than it adds. Omitting
  them would remove terms from the left side of~\eqref{eq:local-pieces-sum}.
  \item \emph{$B'$ may depend on $M$.} The decomposition of
  $M\triangle B$ and the cuts depend on the current matching, so $B'$ is
  correlated with $M$. This causes no difficulty:
  \cref{clm:simultaneous,clm:pieces-sum} hold in every outcome, the
  selection probability in \cref{clm:selection} holds conditionally on
  every $(F,M)$, and the bounds
  $(1-2/L)\mu_e\le\Pr(e\in B')\le\mu_e$ of \cref{clm:cutting} hold
  conditionally on every $(F,M,B)$.
\end{itemize}

\subsection{Locality}

\begin{claim}[Radius]\label{clm:radius}
If the previous matching is computed by a local algorithm of radius
$R_{j-1}$, then $M_{\rm new}$ is computed by a local algorithm of radius
$R_j\le R_{j-1}+4\ell+4$.
\end{claim}

\begin{proof}
For each round and each canonical candidate, store two independent random
variables (for the proposal and for the extra keep step) at the
least-identifier vertex of the candidate. All local computations that
encounter the same candidate use the same stored variables, so all local
answers describe one consistent global matching.

To determine the update at $v$, enumerate the present candidates containing
$v$ and the present candidates conflicting with them; all their vertices are
within distance $2\ell$ of $v$ in $F$. For each, evaluate $\sigma_z$,
$\lambda_z(\sigma_z)$ and the stored proposal variable. Deciding whether a
candidate is kept needs only the proposals of the candidates conflicting
with it, not their keep decisions. Each previous-round partner query is
rooted at a vertex $z$ within distance $2\ell$ of $v$ in $F$ and uses
radius $R_{j-1}$ around $z$; one more step covers the incident-edge checks
in $\sigma_z$. Thus $R_j\le R_{j-1}+2\ell+1\le R_{j-1}+4\ell+4$. An absent
edge is inspected only as an indicator and never makes its far endpoint
reached, so all randomness used lies on present candidate walks.
\end{proof}

\subsection{Proof of \texorpdfstring{\cref{lem:local}}{Lemma 3.1}}

Start with $M_0=\varnothing$ and, for $j=1,\ldots,k$, obtain $M_j$ from
$M_{j-1}$ by one round, using fresh randomness and the conditional
probabilities computed from the known law of $(F,M_{j-1},B)$. Let $B'_j$
denote the matching $B'$ of round $j$. By
\cref{clm:one-round,clm:cutting},
\[
 \Pr(e\in M_j)=(1-t)\Pr(e\in M_{j-1})+t\,\Pr(e\in B'_j),
 \qquad (1-2/L)\mu_e\le\Pr(e\in B'_j)\le\mu_e .
\]
Induction gives
$(1-2/L)\bigl(1-(1-t)^j\bigr)\mu_e\le \Pr(e\in M_j)\le\mu_e$. Our
parameters give $2/L\le h/2$ and $(1-t)^k\le e^{-tk}\le h/2$, hence
$(1-2/L)(1-(1-t)^k)\ge(1-h/2)^2\ge1-h$. Setting $\Lcal(F)=M_k$ proves
\eqref{eq:local-marginal-guarantee}. By \cref{clm:radius} with $R_0=0$,
the radius is at most $k(4\ell+4)=R(D,h)$.
\qed

\begin{table}[t]
\centering\small
\begin{tabular}{@{}lll@{}}
\toprule
Symbol & Meaning & Value / role\\
\midrule
$B$, $\mu_e$ & reference matching and its marginals & target of the lemma\\
$L$ & cutting period & $\lceil 4/h\rceil$; cutting loses $\le 2/L\le h/2$\\
$\ell$ & maximum length of a piece & $2L+1$\\
$d$ & bound on present conflicting candidates & $4(\ell+1)^4(D+1)^{\ell+2}$\\
$\lambda_c$ & $\Pr(c \text{ is a piece}\mid\sigma_c)$ & precomputed lookup table\\
$t$ & common multiplier & $1/(4(d+1))$\\
$k$ & number of rounds & $\lceil t^{-1}\log(2/h)\rceil$; leaves $(1-t)^k\le h/2$\\
$R(D,h)$ & locality radius & $k(4\ell+4)$\\
\bottomrule
\end{tabular}
\caption{Parameters of \cref{lem:local}. All of them depend only on $D$ and
$h$.}
\label{tab:local-params}
\end{table}

\begin{remark}[What the preprocessing assumption supplies]
Every value $\lambda_c(\sigma)$ is fixed from the joint input law and the
already constructed previous rounds before the realization is observed.
There are finitely many such values. Computing them may require global,
expensive preprocessing, but evaluating $\lambda_c(\sigma_c)$ on the
observed local information is local. Thus \cref{lem:local} is an existence
statement with unrestricted distributional preprocessing; this suffices
because it is used only in the analysis of the algorithm of
\cref{thm:main}, never in the algorithm itself.
\end{remark}

Summing \eqref{eq:local-marginal-guarantee} against nonnegative weights
gives $\E[w(\Lcal(F))]\ge(1-h)\E[w(B)]$ with no additive error and no
assumption on the range of the weights. Summing the upper bound over the
edges at a vertex shows that every vertex is matched by $\Lcal(F)$ with
probability at most its matching probability in $B$.
\section{Covariance for Local Computations}\label{sec:covariance}

The local algorithm of \cref{lem:local} will be run on an
independent-edge random graph after vertices of large realized degree are
trimmed (\cref{sec:reference-local}). We now show that the outputs of such
local computations at two vertices $u,v$ can be correlated only if $u$ and
$v$ are joined by a short path of \emph{realized} edges. The key feature is
that the bound depends on the expected realized degree $\Lambda$, not on
the degree of the base graph, which may be as large as $1/p$.

\begin{lemma}[Covariance for local computations]\label{lem:covariance}
Let $H=(V,E)$ be a finite simple graph, and let $F$ contain each edge
independently with probability $\theta_e\in[0,1]$, where
$\max_{v}\sum_{e\ni v}\theta_e\le\Lambda$. The random input consists of
the edge indicators of $F$ and independent random variables assigned to
the vertices, all mutually independent. For each $v$, let $Y_v\in[0,1]$
be determined by a finite adaptive computation starting at $v$ such that:
\begin{enumerate}
  \item randomness assigned to a vertex is used only after that vertex has
  been reached from $v$ by a path of at most $R$ present edges of $F$;
  \item an edge indicator is inspected only from an already reached
  endpoint (joined to $v$ by a path of at most $R$ present edges already inspected by the computation);
  \item each next inspection is determined by the previous answers and by
  fixed information (which may include the base graph, the input law, and
  precomputed conditional probabilities).
\end{enumerate}
Let $F'$ be an independent copy of $F$, and let $\dist_{F\cup F'}(u,v)$
denote the length of a shortest path between $u$ and $v$ in $F\cup F'$.
Then for all $u,v$,
\begin{equation}\label{eq:active-covariance-pair}
  |\Cov(Y_u,Y_v)|\le\Pr\bigl(\dist_{F\cup F'}(u,v)\le 2R+1\bigr),
\end{equation}
and consequently
\begin{equation}\label{eq:active-covariance-row}
  \sup_{u\in V}\sum_{v\in V}|\Cov(Y_u,Y_v)|
  \le \sum_{j=0}^{2R+1}(2\Lambda)^j .
\end{equation}
\end{lemma}

\begin{example}\label{ex:cov-toy}
Let $H$ be the path $u' - u - v - v'$ with $\theta_e=1/2$ on every edge, and let
$Y_x=\ind{x\text{ is isolated in }F}$. Computing $Y_x$ inspects only the
edges at $x$, so $R=0$. Then $\Pr(Y_u=1)=\Pr(Y_v=1)=1/4$,
$\Pr(Y_u=Y_v=1)=1/8$ and $\Cov(Y_u,Y_v)=1/16$, while the right-hand side of
\eqref{eq:active-covariance-pair} is $\Pr(uv\in F\cup F')=3/4$. For the
non-adjacent pair $u',v$ both sides are zero.
\end{example}

\begin{figure}[t]
\centering
\begin{tikzpicture}[x=1cm,y=1cm]
  \node[vtx,label={[vlab]below:$u$}] (u) at (0,0) {};
  \node[vtx] (u1) at (1,0.5) {};
  \node[vtx,label={[vlab]above:$z$}] (z) at (2.2,0.7) {};
  \node[vtx] (v1) at (3.4,0.5) {};
  \node[vtx,label={[vlab]below:$v$}] (v) at (4.4,0) {};
  \draw[matchedge] (u)--(u1)--(z);
  \draw[Fpedge] (v)--(v1)--(z);
  \node[font=\small] at (2.2,-0.8) {(a) meet at a vertex $z$: length $\le 2R$};
  \begin{scope}[shift={(6.6,0)}]
    \node[vtx,label={[vlab]below:$u$}] (U) at (0,0) {};
    \node[vtx] (U1) at (1,0.5) {};
    \node[vtx,label={[vlab]above:$x$}] (x) at (2,0.7) {};
    \node[vtx,label={[vlab]above:$y$}] (y) at (3,0.7) {};
    \node[vtx] (V1) at (4,0.5) {};
    \node[vtx,label={[vlab]below:$v$}] (V) at (5,0) {};
    \draw[matchedge] (U)--(U1)--(x);
    \draw[Fpedge] (V)--(V1)--(y);
    \draw[mred,line width=1.4pt,decorate,decoration={snake,amplitude=1pt,segment length=5pt}] (x)--(y);
    \node[font=\small] at (2.5,-0.8) {(b) meet at an edge $xy$: length $\le 2R+1$};
  \end{scope}
  \begin{scope}[shift={(1.3,-1.6)}]
    \draw[matchedge] (0,0)--(0.7,0); \node[right,font=\small] at (0.75,0) {explored by $u$ in $F$};
    \draw[Fpedge] (4.0,0)--(4.7,0); \node[right,font=\small] at (4.75,0) {explored by $v$ in $F'$};
    \draw[mred,line width=1.4pt,decorate,decoration={snake,amplitude=1pt,segment length=5pt}] (8.0,0)--(8.7,0);
    \node[right,font=\small,align=left] at (8.75,0) {indicators differ,\\so present in $F$ or $F'$};
  \end{scope}
\end{tikzpicture}
\caption{The two ways in which the computation at $v$ (on $F'$) can first
disagree between the inputs $Z$ and $X'$. In (a) it reads randomness at a
vertex $z$ that the computation at $u$ reached in $F$. In (b) it reads the
indicator of an edge $xy$ that the computation at $u$ inspected from the
other endpoint; since the two inputs disagree on it, $xy$ is present in
$F$ or in $F'$. In both cases $u$ and $v$ are close in $F\cup F'$.}
\label{fig:splice}
\end{figure}
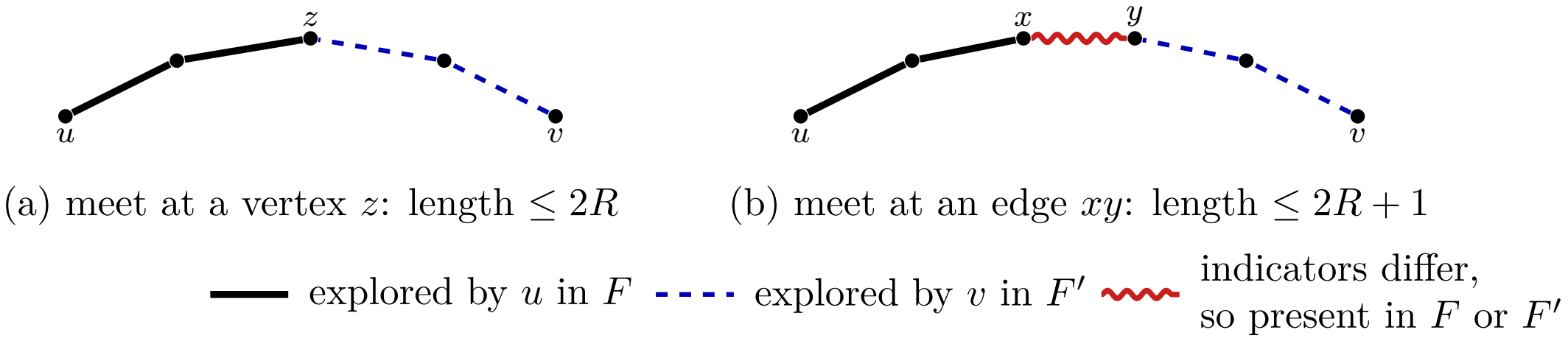

\paragraph{Idea of the proof.}
We run the computation for $Y_u$ on the input $X$, and build a hybrid input
$Z$ that agrees with $X$ on everything $u$ looked at and with an
independent copy $X'$ everywhere else. The pair $(Y_u(X),Y_v(Z))$ has the
same law as $(Y_u(X),Y_v(X))$, while $Y_v(X')$ is independent of $Y_u(X)$.
So the covariance is at most the probability that the computation at $v$
gives different answers on $Z$ and on $X'$. This can happen only if the
computation at $v$, which explores $F'$, runs into something that the
computation at $u$, which explores $F$, has inspected. That creates a short
path in $F\cup F'$ (\cref{fig:splice}).

\begin{proof}[Proof of \cref{lem:covariance}]
Treat each edge indicator, and the collection of variables assigned to each
vertex, as independent coordinates of the input; only finitely many are
relevant. Let $X,X'$ be independent inputs. Run the computation of
$Y_u(X)$ and let $\mathcal T$ be its transcript (which coordinates were
inspected, and their values); let $\mathcal R$ be the set of inspected
coordinates. Because every next inspection depends only on what has been
revealed, the uninspected coordinates are, conditional on $\mathcal T$,
still independent with their original laws.

\emph{The splice.} Let $Z$ agree with $X$ on $\mathcal R$ and with $X'$
elsewhere. Then $\Law(Z\mid\mathcal T)=\Law(X\mid\mathcal T)$, and since
$Y_u(X)$ is a function of $\mathcal T$,
$\Law(Y_u(X),Y_v(Z))=\Law(Y_u(X),Y_v(X))$. On the other hand $Y_v(X')$ is
independent of $Y_u(X)$. Using $0\le Y_u,Y_v\le1$,
\begin{equation}\label{eq:splice-disagreement}
 |\Cov(Y_u,Y_v)|
 =\bigl|\E\bigl[Y_u(X)\bigl(Y_v(Z)-Y_v(X')\bigr)\bigr]\bigr|
 \le\Pr\bigl(Y_v(Z)\ne Y_v(X')\bigr).
\end{equation}

\emph{The disagreement creates a short path.} Suppose $Y_v(Z)\ne Y_v(X')$.
Run the two computations at $v$ side by side until the first inspected
coordinate on which $Z$ and $X'$ differ. Up to that point they receive the
same answers and reach the same vertices, along present edges of $F'$. The
differing coordinate lies in $\mathcal R$, since $Z=X'$ off $\mathcal R$.
\begin{itemize}
  \item If it is the randomness of a vertex $z$, then $z$ was reached from
  $u$ in $F$ within $R$ edges and from $v$ in $F'$ within $R$ edges, so
  $\dist_{F\cup F'}(u,v)\le2R$ (\cref{fig:splice}(a)).
  \item If it is the indicator of an edge $xy$, the computation at $u$
  inspected it from an endpoint $x$ reached in $F$ and the computation at
  $v$ from an endpoint reached in $F'$. If that endpoint is also $x$ we are
  in the previous case. Otherwise it is $y$; the two values of the indicator
  differ, so $xy$ is present in $F$ or $F'$, giving a walk of length at most
  $2R+1$ (\cref{fig:splice}(b)).
\end{itemize}
Together with \eqref{eq:splice-disagreement} this proves
\eqref{eq:active-covariance-pair}.

\emph{Summing.} The edges of $F\cup F'$ are independent, and each is
present with probability $1-(1-\theta_e)^2\le2\theta_e$, so every vertex
has expected degree at most $2\Lambda$ in $F\cup F'$. By a union bound over
walks, the expected number of vertices within distance $j$ of $u$ is at
most $\sum_{i\le j}(2\Lambda)^i$, which gives
\eqref{eq:active-covariance-row}.
\end{proof}

\paragraph{Inspecting absent edges.}
An absent edge may be inspected from a reached endpoint without making
its other endpoint reached. The computation cannot then use randomness
assigned to the other endpoint merely because the base edge exists. In
the coupling proof, an edge inspected by both computations supplies the
extra connecting edge only when its two indicator values differ; in that
case the edge is present in one of the two independent realizations. The
local matching construction in \cref{lem:local} follows exactly this
restriction.
\section{From Bounded Degree to Bounded Expected Degree}
\label{sec:reference-local}

\Cref{lem:local} requires the maximum degree to be at most $D$ in
\emph{every} outcome. The realized crucial graph only has bounded
\emph{expected} degree: a vertex occasionally has many realized crucial
edges. We therefore trim such vertices first. This section shows that
trimming costs little weight and that, after trimming, we still get both
the edgewise guarantee and a covariance bound depending only on the
expected degree.

The hypothesis is phrased through a fractional matching $y$ that dominates
both the edge probabilities (up to a factor $1/s$) and the marginals of the
reference matching. This lets us charge the trimming loss to
$\sum_ew_ey_e$, even though the reference matching may depend on the entire
realization.

\begin{lemma}\label{lem:reference-local}
Let $H=(V,E)$ be a finite simple graph with nonnegative weights $w_e$, and
let $y$ be a fractional matching:
\[
 y_e\ge0,\qquad\sum_{e\ni v}y_e\le1\quad(v\in V),\qquad W_y:=\sum_ew_ey_e .
\]
Fix $s\in(0,1]$ and $h\in(0,1)$. Let $F$ have independent edges with
probabilities $\theta_e\le y_e/s$, and let $B\subseteq F$ be any random
matching with $\Pr(e\in B)\le y_e$. Then there is a randomized algorithm
$\Lcal_{s,h}$ with output $M=\Lcal_{s,h}(F)\subseteq F$ such that
\begin{align}
 \Pr(e\in M)&\le y_e\quad(e\in E),\label{eq:reference-local-caps}\\
 \E[w(M)]&\ge\E[w(B)]-2hW_y.\label{eq:reference-local-value}
\end{align}
Moreover, with $U_v=\ind{v\notin V(M)}$,
\begin{equation}\label{eq:reference-local-covariance}
 \sup_u\sum_{v\in V}|\Cov(U_u,U_v)|\le K_{\rm cov}(s,h),
\end{equation}
where
\begin{align}
 D(s,h)&=\left\lceil\frac{2}{hs^2}\right\rceil+2,
   \label{eq:reference-local-degree}\\
 R_{\rm raw}(s,h)&=R(D(s,h),h)+2,
   \label{eq:reference-local-radius}\\
 K_{\rm cov}(s,h)&=\sum_{j=0}^{2R_{\rm raw}(s,h)+1}(2/s)^j,
   \label{eq:reference-local-constant}
\end{align}
and $R(D,h)$ is the radius of \cref{lem:local}. The algorithm uses $F$ and
fresh independent randomness assigned to vertices, and $K_{\rm cov}(s,h)$
depends only on $s$ and $h$.
\end{lemma}

\begin{proof}[Proof of \cref{lem:reference-local}]
Write $D=D(s,h)$, and write $\deg_F(v)$ for the degree of a vertex $v$ in
$F$.

\emph{Step 1: trimming.} Delete every edge of $F$ incident to a vertex of
degree larger than $D$ in $F$, obtaining $\widehat F$, and let
$\widehat B=B\cap E(\widehat F)$. Every realization of $\widehat F$ has
maximum degree at most $D$, and $\widehat B$ is a matching with
$\Pr(e\in\widehat B)\le y_e$.

\emph{Step 2: the trimming loss.} The hypotheses give
\begin{equation}\label{eq:raw-reference-bounds}
 \max_v\sum_{e\ni v}\theta_e\le1/s,
 \qquad
 \sum_ew_e\theta_e\le W_y/s .
\end{equation}
Fix $e=uv$ with $\theta_e>0$. Conditional on $e\in F$, the other edges at
$u$ keep their independent laws, and their expected number is at most
$1/s$. Since $\deg_F(u)>D$ requires at least $D\ge D-1$ other edges,
Markov's inequality gives
$\Pr(\deg_F(u)>D\mid e\in F)\le1/(s(D-1))$, and likewise at $v$. Hence
\[
 \Pr\bigl(e\in E(F)\setminus E(\widehat F)\bigr)
 \le\frac{2\theta_e}{s(D-1)} .
\]
Every edge of $B\setminus\widehat B$ is a realized, deleted edge, so by
\eqref{eq:raw-reference-bounds} and the choice of $D$,
\begin{equation}\label{eq:weighted-trimming-loss}
 \E\bigl[w(B)-w(\widehat B)\bigr]
 \le\sum_ew_e\,\Pr\bigl(e\in E(F)\setminus E(\widehat F)\bigr)
 \le\frac{2W_y}{s^2(D-1)}\le hW_y .
\end{equation}
This estimate never conditions on $e\in B$, so it needs no independence
between $B$ and the deletions.

\emph{Step 3: apply \cref{lem:local}.} Apply \cref{lem:local} with accuracy
$h$ to the joint law of $(\widehat F,\widehat B)$; its only requirement is the
degree bound, which holds in every outcome. The output
$M=\Lcal(\widehat F)\subseteq\widehat F$ satisfies
$(1-h)\Pr(e\in\widehat B)\le\Pr(e\in M)\le\Pr(e\in\widehat B)\le y_e$,
which is \eqref{eq:reference-local-caps}. Summing against $w$ and using
$\E[w(\widehat B)]\le W_y$,
\[
 \E[w(M)]\ge(1-h)\E[w(\widehat B)]\ge\E[w(\widehat B)]-hW_y
 \ge\E[w(B)]-2hW_y .
\]

\emph{Step 4: locality in $F$ and covariance.} The law of
$(\widehat F,\widehat B)$ is used only to precompute the tables
$\lambda_c$. At run time the algorithm reads $\widehat F$ and fresh vertex
randomness; it never samples $B$ and never reuses any randomness from the
definition of $B$. Whether an edge $uv$ survives trimming is decided from a
reached endpoint $u$ as follows: read the indicator of $uv$ in $F$; if it is
absent, $v$ is not reached; if it is present, $v$ is reached along a
present edge, and the degrees of $u$ and $v$ in $F$ are read from their
incident indicators. Every path in $\widehat F$ is a path of present edges
of $F$, and these degree checks add at most two steps. So the composed
algorithm is a local computation of radius $R_{\rm raw}(s,h)$ in $F$ in the
sense of \cref{lem:covariance}. Applying \cref{lem:covariance} with
$\Lambda=1/s$ gives \eqref{eq:reference-local-covariance}.
\end{proof}
\section{The Non-Crucial Edges}
\label{sec:noncrucial}

Throughout this section, fix a threshold $b>0$ and let $N\subseteq E$ be
any set of edges with $x_e/p_e\le b$ for every $e\in N$. In
\cref{sec:direct-proof}, $N$ will be the set of non-crucial edges
for the thresholds chosen there, and the set $A$ below will be the set of
vertices left available by the crucial matching.

We adapt the fractional matching construction of Derakhshan and
Saneian~\cite{DBLP:conf/icalp/DerakhshanS25} to such a set $N$. Their normalization, use of
negative association, and per-edge survival argument remain unchanged in
spirit. The new estimates are the bound on the fractional coordinates
(\cref{clm:g-small}) and the covariance-based concentration bound
(\cref{clm:Z-variance}). We include the argument because their
non-crucial-edge lemma is stated for an absolute threshold on $x_e$ and
therefore cannot be applied verbatim here.

\begin{lemma}[Matching the non-crucial edges]
\label{lem:noncrucial}
Fix $h,\beta\in(0,1/10]$ and $K\ge1$, and define
\begin{equation}
 \kappa=\frac{h^3\beta^2}{10^5},
 \qquad
 b_0(K)=\min\left\{
   \frac{\kappa\beta^2}{6},
   \frac{h^3\beta^6}{10^5K}
 \right\}.
 \label{eq:low-parameters}
\end{equation}
Let $N\subseteq E$ satisfy $x_e/p_e\le b\le b_0(K)$ for every
$e\in N$. Let $M$ be a random matching and let $A \subseteq V \setminus V(M)$ be a random set
such that the pair $(M, A)$ is independent of the pair consisting of $Q$ and the
actual realization of the edges in $N$. Write
$I_v=\ind{v\in A}$, $\pi_v=\Pr(v\in A)$, and
$\pi_{uv}=\Pr(u,v\in A)$. Suppose
\begin{align}
 \pi_v&\ge\beta, &&v\in V,
 \label{eq:low-individual-floor}\\
 \pi_{uv}&\ge\beta^2, &&uv\in N,
 \label{eq:low-pair-floor}\\
 \sum_{e\ni v,\ e\in N}x_e&\le \pi_v, &&v\in V,
 \label{eq:low-capacity-assumption}\\
 \sup_u\sum_v|\Cov(I_u,I_v)|&\le K.
 \label{eq:low-cov-assumption}
\end{align}
If
\begin{equation}
 r\ge \frac{6}{\kappa\beta^2p},
 \label{eq:low-r-samples}
\end{equation}
then the queried and realized edges of $N$ with both endpoints in $A$
contain a random matching $M_N$ satisfying
\begin{equation}
 \E[w(M_N)]\ge(1-3h)\sum_{e\in N}w_ex_e.
 \label{eq:low-value-conclusion}
\end{equation}
\end{lemma}

\begin{proof}
We begin with notation. For $e=uv\in N$, let
\begin{equation}
 q_e=\Pr(e\in Q),
 \qquad
 g_e=\frac{x_e}{p_e q_e\pi_{uv}}.
 \label{eq:low-notation}
\end{equation}
We may assume that $x_e>0$ for every $e\in N$. An edge with $x_e=0$
contributes nothing to $\sum_{e\in N}w_ex_e$, and removing it from $N$
preserves every hypothesis of the lemma. For every vertex $v$ write
$N(v)=\{u:uv\in N\}$, and for all vertices $u,v$ let
\[
 c_{uv}=\Cov(I_u,I_v).
\]
By \eqref{eq:low-capacity-assumption},
$\sum_{u\in N(v)}x_{uv}\le\pi_v\le1$. Since
$x_e/p_e\le b$ and $p_e\le1$, every $e\in N$ also satisfies
$x_e\le b$.

\paragraph{Independence facts.}
The set $Q$ is built from samples that are independent of the actual
realization $\mathcal G$, so
\begin{equation}
 \Pr(e \in \mathcal Q) = \Pr(e\in Q)\Pr(e\in\mathcal G)=p_eq_e.
 \label{eq:low-se}
\end{equation}
Since $x_e>0$, \eqref{eq:sample-inclusion} gives
$q_e\ge\min\{1/3,\,rx_e/3\}>0$. Together with $p_e>0$ and
\eqref{eq:low-pair-floor}, this shows that $p_e q_e\pi_{uv}>0$, so $g_e$
is well defined. For
$e\in N$, the indicator $\ind{e\in\mathcal Q}=\ind{e\in Q}\ind{e\in\mathcal G}$
is a function of $Q$ and of the actual realization of the edges in $N$.
By hypothesis, $A$ is independent of this pair. Hence the family
$(\ind{e\in\mathcal Q})_{e\in N}$ is independent of $A$, and for all
$e=uv\in N$ and all vertices $w$,
\begin{equation}
 \Pr(e\in\mathcal Q\mid A)=p_e q_e,
 \qquad
 \E\bigl[I_w\ind{e\in\mathcal Q}\bigr]=\pi_w p_e q_e,
 \qquad
 \Pr(e\in\mathcal Q,\ u,v\in A)=p_e q_e\pi_{uv}.
 \label{eq:low-independence}
\end{equation}
Finally, the definition of $g_e$ gives the identity
\begin{equation}
 g_e\,p_e q_e\,\pi_{uv}=x_e
 \qquad(e=uv\in N),
 \label{eq:low-normalization}
\end{equation}
which is the reason for this choice of $g_e$.

\begin{claim}[Small coordinates]
\label{clm:g-small}
Every $e\in N$ satisfies
\begin{equation}
 g_e\le\frac{\kappa}{2}\le\frac h4.
 \label{eq:g-small}
\end{equation}
\end{claim}

\begin{proof}
Write $e=uv$.
Substituting \eqref{eq:low-notation} into the definition of $g_e$ and using
the pair floor \eqref{eq:low-pair-floor}, $1/\pi_{uv}\le1/\beta^2$,
gives
\begin{equation}
 g_e=\frac{x_e}{p_eq_e\pi_{uv}}
 \le\frac{x_e}{p_eq_e\beta^2}.
 \label{eq:g-small-start}
\end{equation}
By \cref{lem:sampling-properties},
$q_e\ge\min\{1/3,\,rx_e/3\}$, so at least one of the following two
cases holds.

\emph{Case $q_e\ge1/3$.} Then $1/q_e\le3$. Using $x_e/p_e\le b$ and
the first term $b\le\kappa\beta^2/6$ in the definition of $b_0$,
\[
 g_e
 \le\frac{3x_e}{p_e\beta^2}
 \le\frac{3b}{\beta^2}
 \le\frac{3}{\beta^2}\cdot\frac{\kappa\beta^2}{6}
 =\frac{\kappa}{2}.
\]

\emph{Case $q_e\ge rx_e/3$.} Then $1/q_e\le3/(rx_e)$ and the factor
$x_e$ cancels. Using $p_e\ge p$ and \eqref{eq:low-r-samples},
\[
 g_e
 \le\frac{x_e}{p_e\beta^2}\cdot\frac{3}{rx_e}
 =\frac{3}{rp_e\beta^2}
 \le\frac{3}{rp\beta^2}
 \le\frac{3}{\beta^2}\cdot\frac{\kappa\beta^2}{6}
 =\frac{\kappa}{2}.
\]

In both cases $g_e\le\kappa/2$. Finally,
$\kappa/2=h^3\beta^2/(2\cdot10^5)\le h/4$ because $h,\beta\le1$.
\end{proof}

The first case is where our ratio threshold $x_e/p_e\le b$ replaces the
absolute threshold on $x_e$ used in~\cite{DBLP:conf/icalp/DerakhshanS25}: the factor $1/p_e$ in
$g_e$ is absorbed by the threshold itself, without any lower bound on
$p_e$.

\paragraph{Vertex loads.}
For a vertex $v$, define the load
\begin{equation}
 L_v=\sum_{u\in N(v)}g_{uv}I_u\ind{uv\in\mathcal Q},
 \label{eq:Yv-definition}
\end{equation}
and, for an edge $e\in N$ incident to $v$, let $L_v^{-e}$ denote the
same sum with the summand of $e$ removed. All coefficients are
nonnegative, so $0\le L_v^{-e}\le L_v$.

\begin{claim}[Mean of the load]
\label{clm:Y-mean}
For every vertex $v$,
\begin{equation}
 \E[L_v]=\sum_{u\in N(v)}\frac{x_{uv}\pi_u}{\pi_{uv}}
 \le1+\frac h8.
 \label{eq:Y-mean}
\end{equation}
\end{claim}

\begin{proof}
By linearity, \eqref{eq:low-independence}, and
\eqref{eq:low-normalization},
\[
 \E[L_v]
 =\sum_{u\in N(v)}g_{uv}\,\E\bigl[I_u\ind{uv\in\mathcal Q}\bigr]
 =\sum_{u\in N(v)}g_{uv}\,\pi_u p_{uv} q_{uv}
 =\sum_{u\in N(v)}\frac{x_{uv}\pi_u}{\pi_{uv}}.
\]
This is the equality in \eqref{eq:Y-mean}. To compare it with the
capacity, write $\pi_{uv}=\pi_u\pi_v+c_{uv}$. Then
\[
 \frac{\pi_u}{\pi_{uv}}
 =\frac1{\pi_v}\cdot\frac{\pi_u\pi_v}{\pi_{uv}}
 =\frac1{\pi_v}\cdot\frac{\pi_{uv}-c_{uv}}{\pi_{uv}}
 =\frac1{\pi_v}-\frac{c_{uv}}{\pi_v\pi_{uv}},
\]
and therefore
\[
 \E[L_v]
 =\frac{1}{\pi_v}\sum_{u\in N(v)}x_{uv}
  -\sum_{u\in N(v)}\frac{x_{uv}c_{uv}}{\pi_v\pi_{uv}}.
\]
The first term is at most $1$ by \eqref{eq:low-capacity-assumption}.
For the second term, use $x_{uv}\le b$, $\pi_v\ge\beta$ from
\eqref{eq:low-individual-floor}, and $\pi_{uv}\ge\beta^2$ from
\eqref{eq:low-pair-floor}. Since covariance is symmetric,
\eqref{eq:low-cov-assumption} gives
$\sum_u|c_{uv}|=\sum_u|\Cov(I_v,I_u)|\le K$. Hence
\[
 \left|\sum_{u\in N(v)}\frac{x_{uv}c_{uv}}{\pi_v\pi_{uv}}\right|
 \le\frac{b}{\beta\cdot\beta^2}\sum_{u\in N(v)}|c_{uv}|
 \le\frac{bK}{\beta^3}.
\]
By the second term $b\le h^3\beta^6/(10^5K)$ in the definition of
$b_0$,
\[
 \frac{bK}{\beta^3}
 \le\frac{h^3\beta^6}{10^5K}\cdot\frac{K}{\beta^3}
 =\frac{h^3\beta^3}{10^5}
 \le\frac h8.
\]
Combining the two bounds proves \eqref{eq:Y-mean}.
\end{proof}

The variance of $L_v$ has two sources: the randomness of $A$ and the
randomness of $\mathcal Q$. We bound them separately and combine them
with the law of total variance,
\begin{equation}
 \Var(L_v)=\Var\bigl(\E[L_v\mid A]\bigr)+\E\bigl[\Var(L_v\mid A)\bigr].
 \label{eq:total-variance}
\end{equation}

\begin{claim}[Fluctuation from the available set]
\label{clm:Z-variance}
For every vertex $v$, let $Z_v=\E[L_v\mid A]$. Then
\begin{equation}
 Z_v=\sum_{u\in N(v)}\alpha_uI_u,
 \quad\text{where }\alpha_u=\frac{x_{uv}}{\pi_{uv}},
 \qquad\text{and}\qquad
 \Var(Z_v)\le\frac{Kb}{\beta^4}.
 \label{eq:Z-variance}
\end{equation}
\end{claim}

\begin{proof}
Given $A$, the values $I_u$ are fixed. By \eqref{eq:low-independence} and
\eqref{eq:low-normalization},
\[
 \E[L_v\mid A]
 =\sum_{u\in N(v)}g_{uv}I_u\Pr(uv\in\mathcal Q\mid A)
 =\sum_{u\in N(v)}g_{uv}p_{uv} q_{uv}I_u
 =\sum_{u\in N(v)}\frac{x_{uv}}{\pi_{uv}}I_u.
\]
The coefficients satisfy two bounds. Using $x_{uv}\le b$ and
\eqref{eq:low-pair-floor},
\[
 \max_{u\in N(v)}\alpha_u\le\frac{b}{\beta^2}.
\]
Using $\sum_{u\in N(v)}x_{uv}\le\pi_v\le1$,
\[
 \sum_{u\in N(v)}\alpha_u
 \le\frac1{\beta^2}\sum_{u\in N(v)}x_{uv}
 \le\frac{\pi_v}{\beta^2}
 \le\frac1{\beta^2}.
\]
Expanding the variance and applying \eqref{eq:low-cov-assumption},
\begin{align*}
 \Var(Z_v)
 &=\sum_{u\in N(v)}\sum_{u'\in N(v)}\alpha_u\alpha_{u'}c_{uu'}
 \le\sum_{u\in N(v)}\alpha_u
   \left(\max_{u'}\alpha_{u'}\right)
   \sum_{u'\in V}|c_{uu'}|\\
 &\le\frac1{\beta^2}\cdot\frac b{\beta^2}\cdot K
 =\frac{Kb}{\beta^4}.
\end{align*}
\end{proof}

\begin{claim}[Fluctuation from the queried realization]
\label{clm:query-variance}
For every vertex $v$,
\begin{equation}
 \E\bigl[\Var(L_v\mid A)\bigr]\le\kappa.
 \label{eq:query-variance}
\end{equation}
\end{claim}

\begin{proof}
Condition on $A$. The coefficients $\eta_u=g_{uv}I_u$ are then fixed
nonnegative numbers, and
$L_v=\sum_{u\in N(v)}\eta_u\ind{uv\in\mathcal Q}$. By the independence
in \eqref{eq:low-independence}, the conditional law of the indicators
$(\ind{uv\in\mathcal Q})_{u\in N(v)}$ given $A$ equals their unconditional
law. By \cref{lem:sampling-properties}, these indicators are
negatively associated, since a subfamily of a negatively associated
family is again negatively associated. Taking two coordinate functions
on disjoint index sets shows that distinct indicators have nonpositive
covariance. Therefore
\begin{align*}
 \Var(L_v\mid A)
 &=\sum_{u\in N(v)}\eta_u^2\Var\bigl(\ind{uv\in\mathcal Q}\bigr)
  +\sum_{u\ne u'}\eta_u\eta_{u'}
    \Cov\bigl(\ind{uv\in\mathcal Q},\ind{u'v\in\mathcal Q}\bigr)\\
 &\le\sum_{u\in N(v)}\eta_u^2p_{uv} q_{uv}(1-p_{uv} q_{uv})
 \le\sum_{u\in N(v)}g_{uv}^2I_u p_{uv} q_{uv},
\end{align*}
where the last step uses $I_u^2=I_u$. Taking expectations, then using
\eqref{eq:low-normalization} in the form $g_{uv}p_{uv} q_{uv}=x_{uv}/\pi_{uv}$,
\cref{clm:g-small}, and \cref{clm:Y-mean},
\begin{align*}
 \E\bigl[\Var(L_v\mid A)\bigr]
 &\le\sum_{u\in N(v)}g_{uv}\bigl(g_{uv}p_{uv} q_{uv}\bigr)\pi_u
 =\sum_{u\in N(v)}g_{uv}\frac{x_{uv}\pi_u}{\pi_{uv}}\\
 &\le\frac\kappa2\sum_{u\in N(v)}\frac{x_{uv}\pi_u}{\pi_{uv}}
 =\frac\kappa2\E[L_v]
 \le\frac\kappa2\left(1+\frac h8\right)
 \le\kappa.
\end{align*}
\end{proof}

\begin{claim}[Concentration of the load]
\label{clm:Y-tail}
For every vertex $v$,
\begin{equation}
 \Var(L_v)\le2\kappa=\frac{2h^3\beta^2}{10^5}
 \qquad\text{and}\qquad
 \Pr\left(L_v>1+\frac{3h}{4}\right)\le\frac{h\beta^2}{1000}.
 \label{eq:Y-tail}
\end{equation}
\end{claim}

\begin{proof}
By \eqref{eq:total-variance}, \cref{clm:Z-variance}, and
\cref{clm:query-variance},
\[
 \Var(L_v)\le\frac{Kb}{\beta^4}+\kappa.
\]
The second term of $b_0$ gives
\[
 \frac{Kb}{\beta^4}
 \le\frac{K}{\beta^4}\cdot\frac{h^3\beta^6}{10^5K}
 =\frac{h^3\beta^2}{10^5}
 =\kappa,
\]
so $\Var(L_v)\le2\kappa$. For the tail, \cref{clm:Y-mean} gives
$\E[L_v]\le1+h/8$. Hence the event $L_v>1+3h/4$ implies
\[
 L_v-\E[L_v]>\frac{3h}4-\frac h8=\frac{5h}8.
\]
Chebyshev's inequality then gives
\[
 \Pr\left(L_v>1+\frac{3h}{4}\right)
 \le\frac{\Var(L_v)}{(5h/8)^2}
 \le\frac{64}{25h^2}\cdot\frac{2h^3\beta^2}{10^5}
 =\frac{128}{25\cdot10^5}\,h\beta^2
 \le\frac{h\beta^2}{1000}.
\]
\end{proof}

\paragraph{The fractional matching.}
Put $\gamma=1/(1+h)$ and, for $e=uv\in N$, set
\[
 f'_e=\gamma\,g_e\,I_uI_v\,\ind{e\in\mathcal Q}.
\]
Call a vertex $v$ \emph{overloaded} if $L_v>1+h$. Obtain $f$ from $f'$
by setting $f_e=0$ for every edge $e$ with an overloaded endpoint, and
$f_e=f'_e$ otherwise.

\begin{claim}[Feasibility]
\label{clm:f-feasible}
In every outcome, $f$ is a fractional matching with $0\le f_e\le\kappa/2$
for every $e$, and its support consists of queried and realized edges of
$N$ with both endpoints in $A$.
\end{claim}

\begin{proof}
The support statement is immediate from the factor
$I_uI_v\ind{e\in\mathcal Q}$. Every coordinate satisfies
$0\le f_e\le f'_e\le\gamma g_e\le\kappa/2$ by \cref{clm:g-small}.

For the vertex constraint, fix $v$. Each edge $e=uv\in N$ contributes
\[
 f'_e=\gamma I_v\cdot g_{uv}I_u\ind{uv\in\mathcal Q},
\]
which is $\gamma I_v$ times the summand of $e$ in $L_v$. Summing over the
edges at $v$,
\[
 \sum_{e\ni v}f'_e=\gamma I_vL_v\le\gamma L_v.
\]
If $v$ is overloaded, every edge at $v$ has $f_e=0$. Otherwise
$L_v\le1+h$, and
\[
 \sum_{e\ni v}f_e\le\sum_{e\ni v}f'_e\le\gamma(1+h)=1.
\]
\end{proof}

\begin{claim}[Little mass is removed]
\label{clm:f-edge}
For every $e\in N$,
\begin{equation}
 \E[f_e]\ge(1-2h)x_e.
 \label{eq:f-edge-lower}
\end{equation}
\end{claim}

\begin{proof}
Fix $e=uv\in N$ and let
\[
 \mathcal E=\{e\in\mathcal Q,\ u\in A,\ v\in A\}.
\]
By \cref{clm:g-small}, $g_e\le h/4$ and hence $1+h-g_e\ge1+3h/4$. Outside
$\mathcal E$, $f_e=0$. On $\mathcal E$, the summand of $e$ is present
in both loads, so $L_u=L_u^{-e}+g_e$ and $L_v=L_v^{-e}+g_e$. Thus, on
$\mathcal E$, neither endpoint is overloaded exactly when
$L_u^{-e}\le 1+h-g_e$ and $L_v^{-e}\le 1+h-g_e$. In that case
$f_e=\gamma g_e$. Consequently,
\begin{align*}
 \E[f_e]
 &=\gamma g_e\,\Pr\bigl(\mathcal E\cap\{L_u^{-e}\le 1+h-g_e\}
   \cap\{L_v^{-e}\le 1+h-g_e\}\bigr)\\
 &\ge\gamma g_e\Bigl(\Pr(\mathcal E)
   -\Pr\bigl(e\in\mathcal Q,\ L_u^{-e}>1+h-g_e\bigr)
   -\Pr\bigl(e\in\mathcal Q,\ L_v^{-e}>1+h-g_e\bigr)\Bigr),
\end{align*}
where the second step uses a union bound and drops the conditions on
$A$ from the two subtracted events. By \eqref{eq:low-independence},
$\Pr(\mathcal E)=p_e q_e\pi_{uv}$.

We now bound $\Pr(e\in\mathcal Q,\ L_v^{-e}>1+h-g_e)$; the bound at $u$
is identical. Condition on $A$. Then $L_v^{-e}$ is a nondecreasing function
of the indicators $\ind{e'\in\mathcal Q}$ for the edges $e'\ne e$ of $N$
at $v$, because its coefficients $g_{e'}I_{u'}$ are fixed and
nonnegative. The indicator $\ind{e\in\mathcal Q}$ is a nondecreasing
function of a disjoint coordinate. Negative association
(\cref{lem:sampling-properties}) and \eqref{eq:low-independence}
therefore give
\[
 \Pr\bigl(e\in\mathcal Q,\ L_v^{-e}>1+h-g_e\mid A\bigr)
 \le\Pr(e\in\mathcal Q\mid A)\,\Pr\bigl(L_v^{-e}>1+h-g_e\mid A\bigr)
 =p_e q_e\Pr\bigl(L_v^{-e}>1+h-g_e\mid A\bigr).
\]
This is the one-edge conditioning argument of
\cite[Lemmas~5.10--5.11]{DBLP:conf/icalp/DerakhshanS25}. Taking expectations over $A$, and then
using $L_v^{-e}\le L_v$, $1+h-g_e\ge1+3h/4$, and \cref{clm:Y-tail},
\[
 \Pr\bigl(e\in\mathcal Q,\ L_v^{-e}>1+h-g_e\bigr)
 \le p_e q_e\Pr\bigl(L_v^{-e}>1+h-g_e\bigr)
 \le p_e q_e\Pr\left(L_v>1+\frac{3h}4\right)
 \le p_e q_e\frac{h\beta^2}{1000}.
\]
Substituting both bounds and then applying \eqref{eq:low-normalization}
and \eqref{eq:low-pair-floor},
\begin{align*}
 \E[f_e]
 &\ge\gamma g_ep_e q_e\left(\pi_{uv}-\frac{2h\beta^2}{1000}\right)
 =\gamma x_e\left(1-\frac{2h\beta^2}{1000\,\pi_{uv}}\right)\\
 &\ge\gamma x_e\left(1-\frac{h}{500}\right)
 \ge(1-h)\left(1-\frac h{500}\right)x_e
 \ge(1-2h)x_e.
\end{align*}
Here $\gamma=1/(1+h)\ge1-h$.
\end{proof}

\paragraph{Rounding.}
By \cref{clm:f-edge} and linearity of expectation,
\begin{equation}
 \E\left[\sum_{e\in N}w_ef_e\right]
 \ge(1-2h)\sum_{e\in N}w_ex_e.
 \label{eq:f-weight}
\end{equation}
In every outcome, \cref{clm:f-feasible} shows that $f$ is a fractional
matching with coordinates at most $\kappa$. \Cref{lem:small-coordinate-rounding}
therefore gives a matching $M_N$ in the support of $f$ with
\[
 w(M_N)\ge(1-\kappa)\sum_{e\in N}w_ef_e.
\]
By \cref{clm:f-feasible}, $M_N$ uses only queried and realized edges of
$N$ with both endpoints in $A$. Taking expectations, using
\eqref{eq:f-weight} and $\kappa\le h$,
\[
 \E[w(M_N)]
 \ge(1-\kappa)(1-2h)\sum_{e\in N}w_ex_e
 \ge(1-2h-\kappa)\sum_{e\in N}w_ex_e
 \ge(1-3h)\sum_{e\in N}w_ex_e.
\]
This proves \eqref{eq:low-value-conclusion}.
\end{proof}
\section{Proof of the Main Result}\label{sec:direct-proof}

We now combine the tools. Fix $\eps\in(0,1)$ and set
\begin{equation}\label{eq:main-parameters}
 h=\eps/10,\qquad\beta=h,\qquad J=\lceil1/h\rceil.
\end{equation}
Note that $h,\beta\in(0,1/10)$ and $J\ge1/h$. Throughout this section,
$\kappa=h^3\beta^2/10^5$ is the quantity defined in
\eqref{eq:low-parameters} for these values of $h$ and $\beta$.

\begin{claim}\label{clm:basic}
\leavevmode
\begin{enumerate}[label=(\roman*)]
 \item $x$ is a fractional matching: $x_e\ge0$ and $\sum_{e\ni v}x_e\le1$
 for every $v\in V$.
 \item The matchings $M_1,\dots,M_r$ are independent and each has the law of $\OPT$.  In
 particular, for every edge $e$,
 \begin{equation}\label{eq:Q-inclusion-exact}
  \Pr(e\notin Q)=(1-x_e)^r .
 \end{equation}
 \item $\Delta(Q)\le r$ in every outcome.
\end{enumerate}
\end{claim}

\begin{proof}
(i) Since $\OPT$ is a matching, the events $\{e\in\OPT\}$ for $e\ni v$ are
disjoint. Hence
$\sum_{e\ni v}x_e=\Pr(v\in V(\OPT))\le1$.

(ii) The map $\mathcal G\mapsto\MWM(\mathcal G)$ with fixed tie-breaking
is deterministic. Each $\mathcal G_j$ has the law of $\mathcal G$, and the
$\mathcal G_j$ are independent. Hence the $\MWM(\mathcal G_j)$ are independent, each distributed as OPT, and
$\Pr(e\notin Q)=\prod_{j=1}^r\Pr(e\notin \MWM(\mathcal G_j))=(1-x_e)^r$.

(iii) Each $\MWM(\mathcal G_j)$ contributes at most one edge at every vertex.
\end{proof}

\subsection{Choosing the crucial and non-crucial thresholds}

The thresholds are fixed before the instance is examined. Set $a_0=1$ and,
given $a_i$, let
\begin{equation}\label{eq:Ki-definition}
 K_i=1+K_{\rm cov}(a_i,h),
\end{equation}
with $K_{\rm cov}$ the covariance bound \eqref{eq:reference-local-constant} of
\cref{lem:reference-local}, and
\begin{equation}\label{eq:direct-threshold-recursion}
 a_{i+1}=\min\left\{\frac{a_i}{2},\;\frac{\kappa\beta^2}{6},\;
          \frac{h^3\beta^6}{10^5K_i}\right\}.
\end{equation}

\begin{claim}[Properties of the thresholds]\label{clm:thresholds}
For every $0\le i<J$:
\begin{enumerate}[label=(\roman*)]
 \item $1\ge a_i>0$, $K_i\in[1,\infty)$, and $a_{i+1}\le a_i/2<a_i$;
 \item $a_{i+1}\le b_0(K_i)$, where $b_0$ is defined in
 \eqref{eq:low-parameters} with the parameters \eqref{eq:main-parameters};
 \item $a_0,\ldots,a_J$ and $K_0,\ldots,K_{J-1}$ depend only on $\eps$.
\end{enumerate}
\end{claim}

\begin{proof}
We prove (i) by induction on $i$. Suppose $a_i\in(0,1]$. Then
$K_{\rm cov}(a_i,h)$ is a finite sum of nonnegative terms, by
\eqref{eq:reference-local-degree}--\eqref{eq:reference-local-constant}.
Its $j=0$ term equals $1$. Hence $K_i\in[2,\infty)\subseteq[1,\infty)$.
All three terms in
\eqref{eq:direct-threshold-recursion} are therefore positive and finite,
so $0<a_{i+1}\le a_i/2$.

(ii) The last two terms of \eqref{eq:direct-threshold-recursion} are
exactly the two terms defining $b_0(K_i)$ in \eqref{eq:low-parameters}.

(iii) The recursion uses only $h,\beta,\kappa$ and the function
$K_{\rm cov}(\cdot,h)$, whose definition involves only $s$ and $h$.
\end{proof}

\begin{figure}[t]
\centering
\begin{tikzpicture}[x=1cm,y=1cm]
  \draw[thick,-{Stealth}] (0,0)--(13.4,0) node[right,font=\small]{$x_e/p_e$};
  \foreach \x/\lab in {0.6/{a_J},2.6/{\cdots},4.2/{a_{i+1}=b},8.0/{a_i=a},10.4/{\cdots},12.8/{a_0=1}}
     {\draw (\x,0.12)--(\x,-0.12); \node[below,font=\small] at (\x,-0.15) {$\lab$};}
  \fill[agreen!25] (0.0,0.2) rectangle (4.2,0.7);
  \fill[gray!30]  (4.2,0.2) rectangle (8.0,0.7);
  \fill[mred!20]  (8.0,0.2) rectangle (12.8,0.7);
  \node[font=\small] at (2.1,0.45) {non-crucial $N$};
  \node[font=\small] at (6.1,0.45) {$\Emid$: discarded};
  \node[font=\small] at (10.4,0.45) {crucial $C$};
  \draw[decorate,decoration={brace,amplitude=4pt}] (4.2,0.8)--(8.0,0.8)
     node[midway,above=4pt,font=\small]{one of $J$ disjoint bands, weight $\le hW$};
\end{tikzpicture}
\caption{The two thresholds. Not drawn to scale: consecutive thresholds are
extremely far apart, since $a_{i+1}$ must be small compared with
$1/K_{\rm cov}(a_i,h)$. Only the band between $b$ and $a$ is discarded; all other
bands are absorbed into $C$ or $N$.}
\label{fig:thresholds}
\end{figure}
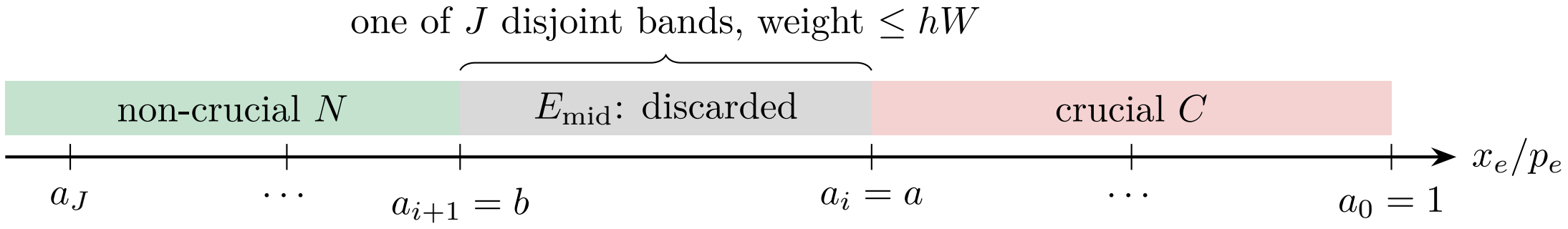

For $0\le i<J$ define the band
\[
 E_i=\Bigl\{e\in E:\ a_{i+1}<\tfrac{x_e}{p_e}<a_i\Bigr\}.
\]
These bands are pairwise disjoint because the intervals
$(a_{i+1},a_i)$ are disjoint. For $S\subseteq E$ write
$W(S)=\sum_{e\in S}w_ex_e$. Since $w_e,x_e\ge0$,
\[
 \sum_{i=0}^{J-1}W(E_i)\le W(E)=W .
\]
Hence there is an index $i\in\{0,\ldots,J-1\}$ with
$W(E_i)\le W/J\le hW$. Fix such an $i$, set $a=a_i$ and $b=a_{i+1}$, and
define (\cref{fig:thresholds})
\[
 C=\Bigl\{e:\tfrac{x_e}{p_e}\ge a\Bigr\},\qquad
 N=\Bigl\{e:\tfrac{x_e}{p_e}\le b\Bigr\},\qquad
 \Emid=E\setminus(C\cup N)=E_i .
\]
Since $b<a$, the three sets $C,N,\Emid$ partition $E$. Write
$W_C=W(C)$, $W_N=W(N)$ and $W_{\rm mid}=W(\Emid)$. Then
$W=W_C+W_N+W_{\rm mid}$, and therefore
\begin{equation}\label{eq:middle-band-loss}
 W_{\rm mid}\le hW,\qquad W_C+W_N\ge(1-h)W .
\end{equation}

\begin{remark}\label{rem:no-i}
The index $i$ and the sets $C,N,\Emid$ depend on the instance. They are
used only in the analysis. The algorithm is the same for every instance:
it takes the union of $r$ sampled maximum-weight matchings. The value of
$r$ chosen below depends only on $\eps$ and $p$. It is large enough for
every possible index $i\in\{0,\ldots,J-1\}$, since it uses the smallest
threshold $a_J\le a_i$.
\end{remark}

\begin{remark}\label{rem:two-thresholds}
\Cref{lem:noncrucial} requires $b\le b_0(K)$ with $K\ge K_{\rm cov}(a,h)$. The
first two terms of \eqref{eq:reference-local-constant} give
$K_{\rm cov}(a,h)\ge1+2/a$. Hence
\[
 b_0(K_{\rm cov}(a,h))\le\frac{h^3\beta^6}{10^5(1+2/a)}<\frac{h^3\beta^6}{2\cdot10^5}\,a<a
\]
for every $a\in(0,1]$. Our bounds therefore force $b<a$, so some edges
lie in neither $C$ nor $N$. The pigeonhole argument above ensures that
these edges carry little weight. Two separated thresholds with a
discarded low-mass band follow \cite{DBLP:conf/stoc/BehnezhadDH20}.
\end{remark}

Finally choose
\begin{equation}\label{eq:query-sample-count}
 C_\eps=\max\left\{\frac{6}{\kappa\beta^2},\;\frac{\log(1/h)}{a_J}\right\},
 \qquad r=\left\lceil\frac{C_\eps}{p}\right\rceil .
\end{equation}
By \cref{clm:thresholds}(iii), $C_\eps$ depends only on $\eps$. Since
$r\ge C_\eps/p$,
\begin{equation}\label{eq:r-consequences}
 r\ge\frac{6}{\kappa\beta^2p}
 \qquad\text{and}\qquad
 r\,a_J\,p\ge\log(1/h).
\end{equation}

\begin{remark}[Size of $C_\varepsilon$]
The constant $C_\varepsilon$ in (\ref{eq:query-sample-count}) is governed by $1/a_J$, and each step of the
recursion (\ref{eq:direct-threshold-recursion}) makes the next threshold exponentially smaller than the current one.
Indeed, for $a = a_i$, the degree cap $D(a,h)$ in (\ref{eq:reference-local-degree}) is polynomial in $1/a$, so by
(\ref{eq:local-parameters}) the radius $R(D(a,h),h)$ of \Cref{lem:local} is $(1/a)^{O(1/h)}$. The covariance bound
$K(a,h)$ in (\ref{eq:reference-local-constant}) sums $(2/a)^j$ over all $j$ up to roughly twice this radius, so it is
exponential in the radius, and by (\ref{eq:direct-threshold-recursion}) the next threshold $a_{i+1}$ is at most a
factor depending only on $h$ times $1/K(a,h)$. Since there are $J = \lceil 1/h \rceil$
steps, our proof gives $C_\varepsilon$ bounded by a tower of exponentials of height
$O(1/\varepsilon)$. Two features combine to produce this growth: the pigeonhole
argument uses $J$ bands, and \Cref{lem:noncrucial} requires each non-crucial threshold to be small
compared with the covariance bound at the previous threshold. We have not tried to
optimize this dependence, and determining the correct dependence on $\varepsilon$
remains open.
\end{remark}
\subsection{The probability space and independence}

All random objects in the analysis are defined on one product space,
built from the following mutually independent sources:
\begin{itemize}
 \item the actual realization $\mathcal G$, consisting of the independent
 indicators $(\ind{e\in\mathcal G})_{e\in E}$;
 \item the samples $\mathcal G_1,\ldots,\mathcal G_r$ used to build $Q$;
 \item the vertex randomness $\xi$ used by the algorithm
 $\Lcal_{a,h}$ of \cref{lem:reference-local} (with $s=a$);
 \item the independent marks $(m_v)_{v\in V}$, where
 $m_v\sim\mathrm{Bernoulli}(\beta)$, used below.
\end{itemize}
For $S\subseteq E$, let $\mathcal G_S=\mathcal G\cap S$ denote the
realization restricted to $S$. Since the edge indicators of $\mathcal G$
are independent and $C,N,\Emid$ are disjoint, the restrictions
$\mathcal G_C$, $\mathcal G_N$ and $\mathcal G_{\Emid}$ are independent.

\begin{claim}\label{clm:independence}
The three random objects
\[
 (\mathcal G_C,\xi,(m_v)_{v\in V}),\qquad \mathcal G_N,\qquad
 (\mathcal G_1,\ldots,\mathcal G_r)
\]
are mutually independent. Consequently, every random variable that is a
function of $(\mathcal G_C,\xi,(m_v)_{v\in V})$ is independent of the pair
$(Q,\mathcal G_N)$. This includes $M_C^0$, $M_C$ and $A$ defined below.
Moreover, $Q$ and $\mathcal G_N$ are independent of each other.
\end{claim}

\begin{proof}
The underlying collection consisting of the edge indicators of
$\mathcal G$, the samples, $\xi$, and the marks is mutually independent.
The three objects are functions of pairwise disjoint subcollections:
$C\cap N=\varnothing$, and the samples, $\xi$, and the marks are separate
sources. Functions of disjoint blocks of independent variables are
mutually independent. The set $Q$ is a function of the samples.

By \cref{lem:reference-local}, the output $M_C^0$ of $\Lcal_{a,h}$ is a
function of its input graph $F=\mathcal G_C$ and of $\xi$. The
reference matching $B$ defined below enters only through its law, which
fixes the precomputed tables of \cref{lem:local}. It is never sampled
during evaluation. Finally, $M_C$ and $A$ are functions of $M_C^0$ and
the marks.
\end{proof}

\subsection{The crucial edges}

\paragraph{Applying \cref{lem:reference-local}.}
We apply \cref{lem:reference-local} with the following instantiation.
\begin{itemize}
 \item Base graph $H=(V,C)$ with the weights $w_e$, $e\in C$.
 \item Fractional matching $y_e=x_e$ for $e\in C$. This is a fractional
 matching on $H$ by \cref{clm:basic}(i), since
 $\sum_{e\ni v,\,e\in C}x_e\le\sum_{e\ni v}x_e\le1$. Here
 $W_y=W_C$.
 \item Parameters $s=a=a_i\in(0,1]$ and $h\in(0,1)$. The lemma allows
 $s=1$.
 \item Random graph $F=\mathcal G_C$, with independent indicators and
 $\theta_e=p_e$. The hypothesis $\theta_e\le y_e/s$ reads
 $p_e\le x_e/a$, which is the definition of $e\in C$.
 \item Reference matching $B$. Let $\mathcal G'$ be an independent
 copy of $\mathcal G$, used only to define a law. Set
 \[
  B=\MWM\bigl(\mathcal G_C\cup\mathcal G'_{E\setminus C}\bigr)\cap C,
 \]
 computed with the tie-breaking rule of $\OPT$. The graph
 $\mathcal G_C\cup\mathcal G'_{E\setminus C}$ contains each edge
 independently with probability $p_e$, so it has the law of
 $\mathcal G$. Hence $B$ has the law of $\OPT\cap C$. In particular,
 $B$ is a matching and $\Pr(e\in B)=x_e=y_e$ for $e\in C$. Moreover,
 $B\subseteq F$, because every edge of $B$ is realized and lies in $C$.
 Finally, $\E[w(B)]=\sum_{e\in C}w_ex_e=W_C$.
\end{itemize}
Let $M_C^0=\Lcal_{a,h}(\mathcal G_C)\subseteq\mathcal G_C$ be the output,
and set $U_v=\ind{v\notin V(M_C^0)}$. By
\eqref{eq:reference-local-caps}, \eqref{eq:reference-local-value} and
\eqref{eq:reference-local-covariance},
\begin{align}
 \Pr(e\in M_C^0)&\le x_e\quad(e\in C),\label{eq:direct-high-upper}\\
 \E[w(M_C^0)]&\ge W_C-2hW_C=(1-2h)W_C,\label{eq:direct-high-value0}\\
 \textstyle\sup_u\sum_v|\Cov(U_u,U_v)|&\le K_{\rm cov}(a,h)=K_{\rm cov}(a_i,h).\label{eq:direct-high-cov0}
\end{align}

\paragraph{Random marking.}
Using the marks, delete every edge of $M_C^0$ with at least one
marked endpoint, and call the result $M_C\subseteq M_C^0$. Let
\begin{equation}\label{eq:direct-A}
 A=\{v:v\notin V(M_C^0)\}\cup\{v:m_v=1\}.
\end{equation}
We check that $A\subseteq V\setminus V(M_C)$. A vertex not matched by
$M_C^0$ is not matched by $M_C\subseteq M_C^0$. A marked vertex has all
its $M_C^0$-edges deleted. The inclusion can be strict: an unmarked
vertex whose $M_C^0$-partner is marked is free in $M_C$ but does not
belong to $A$.

\begin{claim}[Properties of the crucial part]\label{clm:crucial}
With $I_v=\ind{v\in A}$, $\pi_v=\Pr(v\in A)$ and
$\pi_{uv}=\Pr(u,v\in A)$,
\begin{align}
 \E[w(M_C)]&\ge(1-4h)W_C,\label{eq:direct-high-value}\\
 \pi_v&\ge\beta\quad(v\in V),\label{eq:direct-A-floor}\\
 \pi_{uv}&\ge\beta^2\quad(u\ne v),\label{eq:direct-A-pair}\\
 \pi_v&\ge1-\textstyle\sum_{e\ni v,\,e\in C}x_e\quad(v\in V),\label{eq:direct-A-capacity}\\
 \textstyle\sup_u\sum_v|\Cov(I_u,I_v)|&\le K_i.\label{eq:direct-A-cov}
\end{align}
\end{claim}

\begin{proof}
\emph{Value.} Fix $e=uv\in C$, so $u\ne v$. The edge $e$ belongs to
$M_C$ if and only if $e\in M_C^0$ and $m_u=m_v=0$. The marks are
independent of $M_C^0$ by \cref{clm:independence} and of each other.
Hence
\[
 \Pr(e\in M_C)=(1-\beta)^2\Pr(e\in M_C^0).
\]
Multiplying by $w_e\ge0$ and summing over $e$ gives
\[
 \E[w(M_C)]=(1-\beta)^2\E[w(M_C^0)]\ge(1-2h)(1-2h)W_C\ge(1-4h)W_C.
\]
This uses $(1-\beta)^2\ge1-2\beta=1-2h$ and
\eqref{eq:direct-high-value0}.

\emph{Floors.} Since $\{m_v=1\}\subseteq\{v\in A\}$, we get
$\pi_v\ge\Pr(m_v=1)=\beta$. For $u\ne v$,
$\pi_{uv}\ge\Pr(m_u=m_v=1)=\beta^2$.

\emph{Capacity.} Since $M_C^0$ is a matching using only edges of $C$,
the events $\{e\in M_C^0\}$, $e\ni v$, are disjoint. Hence, by
\eqref{eq:direct-high-upper},
\[
 \pi_v\ge\Pr(v\notin V(M_C^0))=1-\sum_{e\ni v,\,e\in C}\Pr(e\in M_C^0)
 \ge1-\sum_{e\ni v,\,e\in C}x_e .
\]

\emph{Covariance.} Note that $1-I_v=(1-U_v)(1-m_v)$. Fix $u\ne v$. The
marks $m_u,m_v$ are independent of each other and of $(U_u,U_v)$.
Therefore
\begin{align*}
 \E[(1-I_u)(1-I_v)]&=(1-\beta)^2\,\E[(1-U_u)(1-U_v)],\\
 \E[1-I_u]\,\E[1-I_v]&=(1-\beta)^2\,\E[1-U_u]\,\E[1-U_v].
\end{align*}
Subtracting the two lines, and using that covariance is unchanged when
both variables are replaced by $1$ minus themselves,
\[
 \Cov(I_u,I_v)=\Cov(1-I_u,1-I_v)=(1-\beta)^2\Cov(U_u,U_v).
\]
For $u=v$ we have $\Var(I_u)\le1/4\le1$. Hence, for every $u$,
\[
 \sum_v|\Cov(I_u,I_v)|\le1+\sum_{v\ne u}|\Cov(U_u,U_v)|
 \le1+K_{\rm cov}(a_i,h)=K_i,
\]
by \eqref{eq:direct-high-cov0} and \eqref{eq:Ki-definition}.
\end{proof}

Without marking, a vertex that is almost always matched by $M_C^0$ would
have $\pi_v\approx0$. The normalization
$g_e=x_e/(p_e q_e\pi_{uv})$ in \cref{lem:noncrucial} would then be
unbounded. Marking gives every vertex an availability floor of $\beta$,
at a cost of at most $2\beta W_C=2hW_C$ of the crucial weight.

\begin{claim}\label{clm:crucial-queried}
$\E[w(M_C\cap Q)]\ge(1-5h)W_C$, and $M_C\cap Q\subseteq\mathcal Q$.
\end{claim}

\begin{proof}
Let $e\in C$. Then $x_e\ge ap_e\ge a_Jp$, because $a=a_i\ge a_J$ by
\cref{clm:thresholds}(i) and $p_e\ge p$. By \eqref{eq:Q-inclusion-exact},
the inequality $1-x_e\le e^{-x_e}$, and \eqref{eq:r-consequences},
\[
 \Pr(e\notin Q)=(1-x_e)^r\le e^{-rx_e}\le e^{-ra_Jp}\le e^{-\log(1/h)}=h .
\]
By \cref{clm:independence}, $M_C$ is independent of $Q$. Hence
\[
 \E[w(M_C\cap Q)]=\sum_{e\in C}w_e\Pr(e\in M_C)\Pr(e\in Q)
 \ge(1-h)\E[w(M_C)]\ge(1-h)(1-4h)W_C\ge(1-5h)W_C ,
\]
using \eqref{eq:direct-high-value}. Finally,
$M_C\subseteq M_C^0\subseteq\mathcal G_C\subseteq\mathcal G$, so
$M_C\cap Q\subseteq Q\cap\mathcal G=\mathcal Q$.
\end{proof}

\subsection{The non-crucial edges}

We apply \cref{lem:noncrucial} with parameters $h$ and $\beta$ from
\eqref{eq:main-parameters}, $K=K_i$, edge set $N$, threshold $b=a_{i+1}$,
matching $M=M_C$, and available set $A$. We verify its hypotheses one by
one.
\begin{itemize}
 \item \emph{Parameter ranges.} $h,\beta\in(0,1/10]$ by
 \eqref{eq:main-parameters}, and $K_i\ge1$ by
 \cref{clm:thresholds}(i).
 \item \emph{Threshold.} Every $e\in N$ satisfies $x_e/p_e\le b$ by
 definition, and $b=a_{i+1}\le b_0(K_i)$ by \cref{clm:thresholds}(ii).
 \item \emph{Structure of $A$.} $M_C$ is a random matching and
 $A\subseteq V\setminus V(M_C)$, as shown after \eqref{eq:direct-A}.
 \item \emph{Independence.} $(M_C,A)$ is independent of
 $(Q,\mathcal G_N)$, and $Q$ is independent of $\mathcal G_N$, by
 \cref{clm:independence}.
 \item \emph{Floors.} \eqref{eq:low-individual-floor} is
 \eqref{eq:direct-A-floor}. \eqref{eq:low-pair-floor} is
 \eqref{eq:direct-A-pair}, applied to the distinct endpoints of an edge
 $uv\in N$.
 \item \emph{Capacity.} By \cref{clm:basic}(i), the partition
 $E=C\cup N\cup\Emid$, $x\ge0$, and \eqref{eq:direct-A-capacity},
 \begin{equation}\label{eq:direct-low-capacity}
  \textstyle\sum_{e\ni v,\,e\in N}x_e
  \le1-\sum_{e\ni v,\,e\in C}x_e-\sum_{e\ni v,\,e\in\Emid}x_e
  \le1-\sum_{e\ni v,\,e\in C}x_e\le \pi_v .
 \end{equation}
 This is \eqref{eq:low-capacity-assumption}.
 \item \emph{Covariance.} \eqref{eq:low-cov-assumption} with $K=K_i$ is
 \eqref{eq:direct-A-cov}.
 \item \emph{Samples.} \eqref{eq:low-r-samples} is the first inequality
 in \eqref{eq:r-consequences}.
\end{itemize}
\Cref{lem:noncrucial} therefore gives a random matching $M_N$ with the
following properties. It consists of edges of $N\cap\mathcal Q$.
Both endpoints of each of its edges lie in $A$. And
\begin{equation}\label{eq:direct-low-value}
 \E[w(M_N)]\ge(1-3h)W_N .
\end{equation}

\subsection{Putting everything together}

\begin{claim}\label{clm:union}
In every outcome, $(M_C\cap Q)\cup M_N$ is a matching contained in
$\mathcal Q$, and
\[
 w(\MWM(\mathcal Q))\ge w(M_C\cap Q)+w(M_N).
\]
\end{claim}

\begin{proof}
Both $M_C\cap Q$ and $M_N$ are matchings. Every vertex covered by
$M_C\cap Q$ lies in $V(M_C)$. Every vertex covered by $M_N$ lies in
$A\subseteq V\setminus V(M_C)$. Hence no vertex is covered by both, and
the union is a matching. The edge sets are disjoint, since they lie in
$C$ and $N$ respectively, so the weight of the union is the sum of the
two weights. Both parts lie in $\mathcal Q$ by
\cref{clm:crucial-queried} and the conclusion of
\cref{lem:noncrucial}. The inequality follows because $\MWM(\mathcal Q)$
has maximum weight among matchings in $\mathcal Q$.
\end{proof}

Taking expectations in \cref{clm:union}, and using
\cref{clm:crucial-queried}, \eqref{eq:direct-low-value}, $W_N\ge0$, and
\eqref{eq:middle-band-loss},
\begin{align*}
 \E[w(\MWM(\mathcal Q))]
 &\ge(1-5h)W_C+(1-3h)W_N
 \ge(1-5h)(W_C+W_N)\\
 &\ge(1-5h)(1-h)W\ge(1-6h)W\ge(1-\eps)W ,
\end{align*}
where the last step uses $6h=0.6\eps\le\eps$. Recall that
$W=\E[w(\MWM(\mathcal G))]$ by \eqref{eq:opt-marginals}. Together with
$\Delta(Q)\le r=\lceil C_\eps/p\rceil$ from \cref{clm:basic}(iii), this
proves \cref{thm:main}. \qed

\begin{remark}[Analysis-only objects]
The matchings $M_C^0$, $M_C$, $M_N$, the marks, and the tables of
\cref{lem:local} are used only to show that $\mathcal Q$ contains a
heavy matching. The algorithm never constructs them. It computes
$\MWM(\mathcal Q)$, whose weight is at least that of
$(M_C\cap Q)\cup M_N$ pointwise. In particular, the possibly expensive
preprocessing in \cref{lem:local} affects neither the algorithm nor its
query bound.
\end{remark}

\bibliography{ref}

@inproceedings{DBLP:conf/stoc/AzarmehrBGR25,
  author       = {Amir Azarmehr and
                  Soheil Behnezhad and
                  Alma Ghafari and
                  Ronitt Rubinfeld},
  editor       = {Michal Kouck{\'{y}} and
                  Nikhil Bansal},
  title        = {Stochastic Matching via In-n-Out Local Computation Algorithms},
  booktitle    = {Proceedings of the 57th Annual {ACM} Symposium on Theory of Computing,
                  {STOC} 2025, Prague, Czechia, June 23-27, 2025},
  pages        = {1055--1066},
  publisher    = {{ACM}},
  year         = {2025},
  url          = {https://doi.org/10.1145/3717823.3718279},
  doi          = {10.1145/3717823.3718279},
  bibsource    = {dblp computer science bibliography, https://dblp.org}
}

@article{DBLP:journals/teco/AssadiKL19,
  author       = {Sepehr Assadi and
                  Sanjeev Khanna and
                  Yang Li},
  title        = {The Stochastic Matching Problem with (Very) Few Queries},
  journal      = {{ACM} Trans. Economics and Comput.},
  volume       = {7},
  number       = {3},
  pages        = {16:1--16:19},
  year         = {2019},
  url          = {https://doi.org/10.1145/3355903},
  doi          = {10.1145/3355903},
  bibsource    = {dblp computer science bibliography, https://dblp.org}
}

@inproceedings{DBLP:conf/focs/BehnezhadD20,
  author       = {Soheil Behnezhad and
                  Mahsa Derakhshan},
  editor       = {Sandy Irani},
     title = {Stochastic Weighted Matching: {$(1-\epsilon)$} Approximation},
  booktitle    = {61st {IEEE} Annual Symposium on Foundations of Computer Science, {FOCS}
                  2020, Durham, NC, USA, November 16-19, 2020},
  pages        = {1392--1403},
  publisher    = {{IEEE}},
  year         = {2020},
  url          = {https://doi.org/10.1109/FOCS46700.2020.00131},
  doi          = {10.1109/FOCS46700.2020.00131},
  bibsource    = {dblp computer science bibliography, https://dblp.org}
}

@inproceedings{DBLP:conf/stoc/BehnezhadDH20,
  author       = {Soheil Behnezhad and
                  Mahsa Derakhshan and
                  MohammadTaghi Hajiaghayi},
  editor       = {Konstantin Makarychev and
                  Yury Makarychev and
                  Madhur Tulsiani and
                  Gautam Kamath and
                  Julia Chuzhoy},
  title        = {Stochastic matching with few queries: {$(1-\epsilon)$} approximation},
  booktitle    = {Proceedings of the 52nd Annual {ACM} {SIGACT} Symposium on Theory
                  of Computing, {STOC} 2020, Chicago, IL, USA, June 22-26, 2020},
  pages        = {1111--1124},
  publisher    = {{ACM}},
  year         = {2020},
  url          = {https://doi.org/10.1145/3357713.3384340},
  doi          = {10.1145/3357713.3384340},
  bibsource    = {dblp computer science bibliography, https://dblp.org}
}

@inproceedings{DBLP:conf/soda/BehnezhadFHR19,
  author       = {Soheil Behnezhad and
                  Alireza Farhadi and
                  MohammadTaghi Hajiaghayi and
                  Nima Reyhani},
  editor       = {Timothy M. Chan},
  title        = {Stochastic Matching with Few Queries: New Algorithms and Tools},
  booktitle    = {Proceedings of the Thirtieth Annual {ACM-SIAM} Symposium on Discrete
                  Algorithms, {SODA} 2019, San Diego, California, USA, January 6-9,
                  2019},
  pages        = {2855--2874},
  publisher    = {{SIAM}},
  year         = {2019},
  url          = {https://doi.org/10.1137/1.9781611975482.177},
  doi          = {10.1137/1.9781611975482.177},
  bibsource    = {dblp computer science bibliography, https://dblp.org}
}

@inproceedings{DBLP:conf/icalp/DerakhshanS25,
  author       = {Mahsa Derakhshan and
                  Mohammad Saneian},
  editor       = {Keren Censor{-}Hillel and
                  Fabrizio Grandoni and
                  Jo{\"{e}}l Ouaknine and
                  Gabriele Puppis},
  title        = {Query Efficient Weighted Stochastic Matching},
  booktitle    = {52nd International Colloquium on Automata, Languages, and Programming,
                  {ICALP} 2025, Aarhus, Denmark, July 8-11, 2025},
  series       = {LIPIcs},
  volume       = {334},
  pages        = {67:1--67:20},
  publisher    = {Schloss Dagstuhl - Leibniz-Zentrum f{\"{u}}r Informatik},
  year         = {2025},
  url          = {https://doi.org/10.4230/LIPIcs.ICALP.2025.67},
  doi          = {10.4230/LIPICS.ICALP.2025.67},
  bibsource    = {dblp computer science bibliography, https://dblp.org}
}

@inproceedings{DBLP:conf/stoc/YoshidaYI09,
  author       = {Yuichi Yoshida and
                  Masaki Yamamoto and
                  Hiro Ito},
  editor       = {Michael Mitzenmacher},
  title        = {An improved constant-time approximation algorithm for maximum matchings},
  booktitle    = {Proceedings of the 41st Annual {ACM} Symposium on Theory of Computing,
                  {STOC} 2009, Bethesda, MD, USA, May 31 - June 2, 2009},
  pages        = {225--234},
  publisher    = {{ACM}},
  year         = {2009},
  url          = {https://doi.org/10.1145/1536414.1536447},
  doi          = {10.1145/1536414.1536447},
  bibsource    = {dblp computer science bibliography, https://dblp.org}
}

@inproceedings{DBLP:conf/soda/YamaguchiM18,
  author       = {Yutaro Yamaguchi and
                  Takanori Maehara},
  editor       = {Artur Czumaj},
  title        = {Stochastic Packing Integer Programs with Few Queries},
  booktitle    = {Proceedings of the Twenty-Ninth Annual {ACM-SIAM} Symposium on Discrete
                  Algorithms, {SODA} 2018, New Orleans, LA, USA, January 7-10, 2018},
  pages        = {293--310},
  publisher    = {{SIAM}},
  year         = {2018},
  url          = {https://doi.org/10.1137/1.9781611975031.21},
  doi          = {10.1137/1.9781611975031.21},
  bibsource    = {dblp computer science bibliography, https://dblp.org}
}

@inproceedings{DBLP:conf/stoc/BrandGPPSSSV26,
  author       = {Jan van den Brand and
                  Inge Li G{\o}rtz and
                  Chirag Pabbaraju and
                  Debmalya Panigrahi and
                  Clifford Stein and
                  Miltiadis Stouras and
                  Ola Svensson and
                  Ali Vakilian},
  editor       = {Aditya Bhaskara and
                  Artur Czumaj},
  title        = {An Optimal Algorithm for Stochastic Vertex Cover},
  booktitle    = {Proceedings of the 58th Annual {ACM} Symposium on Theory of Computing,
                  {STOC} 2026, Salt Lake City, UT, USA, June 22-26, 2026},
  pages        = {1548--1557},
  publisher    = {{ACM}},
  year         = {2026},
  url          = {https://doi.org/10.1145/3798129.3800863},
  doi          = {10.1145/3798129.3800863},
  bibsource    = {dblp computer science bibliography, https://dblp.org}
}

@inproceedings{DBLP:conf/innovations/RubinfeldTVX11,
  author       = {Ronitt Rubinfeld and
                  Gil Tamir and
                  Shai Vardi and
                  Ning Xie},
  editor       = {Bernard Chazelle},
  title        = {Fast Local Computation Algorithms},
  booktitle    = {Innovations in Computer Science - {ICS} 2011, Tsinghua University,
                  Beijing, China, January 7-9, 2011. Proceedings},
  pages        = {223--238},
  publisher    = {Tsinghua University Press},
  year         = {2011},
  url          = {http://conference.iiis.tsinghua.edu.cn/ICS2011/content/papers/36.html},
  bibsource    = {dblp computer science bibliography, https://dblp.org}
}

@inproceedings{DBLP:conf/focs/NguyenO08,
  author       = {Huy N. Nguyen and
                  Krzysztof Onak},
  title        = {Constant-Time Approximation Algorithms via Local Improvements},
  booktitle    = {49th Annual {IEEE} Symposium on Foundations of Computer Science, {FOCS}
                  2008, Philadelphia, PA, USA, October 25-28, 2008},
  pages        = {327--336},
  publisher    = {{IEEE} Computer Society},
  year         = {2008},
  url          = {https://doi.org/10.1109/FOCS.2008.81},
  doi          = {10.1109/FOCS.2008.81},
  bibsource    = {dblp computer science bibliography, https://dblp.org}
}

@inproceedings{DBLP:conf/soda/GamlathKS19,
  author       = {Buddhima Gamlath and
                  Sagar Kale and
                  Ola Svensson},
  editor       = {Timothy M. Chan},
  title        = {Beating Greedy for Stochastic Bipartite Matching},
  booktitle    = {Proceedings of the Thirtieth Annual {ACM-SIAM} Symposium on Discrete
                  Algorithms, {SODA} 2019, San Diego, California, USA, January 6-9,
                  2019},
  pages        = {2841--2854},
  publisher    = {{SIAM}},
  year         = {2019},
  url          = {https://doi.org/10.1137/1.9781611975482.176},
  doi          = {10.1137/1.9781611975482.176},
  bibsource    = {dblp computer science bibliography, https://dblp.org}
}

@inproceedings{DBLP:conf/focs/FeldmanMMM09,
  author       = {Jon Feldman and
                  Aranyak Mehta and
                  Vahab S. Mirrokni and
                  S. Muthukrishnan},
  title        = {Online Stochastic Matching: Beating 1-1/e},
  booktitle    = {50th Annual {IEEE} Symposium on Foundations of Computer Science, {FOCS}
                  2009, Atlanta, Georgia, USA, October 25-27, 2009},
  pages        = {117--126},
  publisher    = {{IEEE} Computer Society},
  year         = {2009},
  url          = {https://doi.org/10.1109/FOCS.2009.72},
  doi          = {10.1109/FOCS.2009.72},
  bibsource    = {dblp computer science bibliography, https://dblp.org}
}

@inproceedings{DBLP:conf/innovations/DerakhshanSX25,
  author       = {Mahsa Derakhshan and
                  Mohammad Saneian and
                  Zhiyang Xun},
  editor       = {Raghu Meka},
  title        = {Query Complexity of Stochastic Minimum Vertex Cover},
  booktitle    = {16th Innovations in Theoretical Computer Science Conference, {ITCS}
                  2025, Columbia University, New York, NY, USA, January 7-10, 2025},
  series       = {LIPIcs},
  volume       = {325},
  pages        = {41:1--41:12},
  publisher    = {Schloss Dagstuhl - Leibniz-Zentrum f{\"{u}}r Informatik},
  year         = {2025},
  url          = {https://doi.org/10.4230/LIPIcs.ITCS.2025.41},
  doi          = {10.4230/LIPICS.ITCS.2025.41},
  bibsource    = {dblp computer science bibliography, https://dblp.org}
}

@inproceedings{DBLP:conf/icalp/DughmiKP23,
  author       = {Shaddin Dughmi and
                  Yusuf Hakan Kalayci and
                  Neel Patel},
  editor       = {Kousha Etessami and
                  Uriel Feige and
                  Gabriele Puppis},
  title        = {On Sparsification of Stochastic Packing Problems},
  booktitle    = {50th International Colloquium on Automata, Languages, and Programming,
                  {ICALP} 2023, Paderborn, Germany, July 10-14, 2023},
  series       = {LIPIcs},
  volume       = {261},
  pages        = {51:1--51:17},
  publisher    = {Schloss Dagstuhl - Leibniz-Zentrum f{\"{u}}r Informatik},
  year         = {2023},
  url          = {https://doi.org/10.4230/LIPIcs.ICALP.2023.51},
  doi          = {10.4230/LIPICS.ICALP.2023.51},
  bibsource    = {dblp computer science bibliography, https://dblp.org}
}

@inproceedings{DBLP:conf/innovations/DughmiKL26,
  author       = {Shaddin Dughmi and
                  Yusuf Hakan Kalayci and
                  Xinyu Liu},
  editor       = {Shubhangi Saraf},
  title        = {Near-Optimal Sparsifiers for Stochastic Knapsack and Assignment Problems},
  booktitle    = {17th Innovations in Theoretical Computer Science Conference, {ITCS}
                  2026, Bocconi University, Milan, Italy, January 27-30, 2026},
  series       = {LIPIcs},
  volume       = {362},
  pages        = {51:1--51:22},
  publisher    = {Schloss Dagstuhl - Leibniz-Zentrum f{\"{u}}r Informatik},
  year         = {2026},
  url          = {https://doi.org/10.4230/LIPIcs.ITCS.2026.51},
  doi          = {10.4230/LIPICS.ITCS.2026.51},
  bibsource    = {dblp computer science bibliography, https://dblp.org}
}

@inproceedings{DBLP:conf/soda/Derakhshan023,
  author       = {Mahsa Derakhshan and
                  Alireza Farhadi},
  editor       = {Nikhil Bansal and
                  Viswanath Nagarajan},
  title        = {Beating {(1} - 1/e)-Approximation for Weighted Stochastic Matching},
  booktitle    = {Proceedings of the 2023 {ACM-SIAM} Symposium on Discrete Algorithms,
                  {SODA} 2023, Florence, Italy, January 22-25, 2023},
  pages        = {1931--1961},
  publisher    = {{SIAM}},
  year         = {2023},
  url          = {https://doi.org/10.1137/1.9781611977554.ch74},
  doi          = {10.1137/1.9781611977554.CH74},
  bibsource    = {dblp computer science bibliography, https://dblp.org}
}

@inproceedings{DBLP:conf/stoc/DerakhshanDH23,
  author       = {Mahsa Derakhshan and
                  Naveen Durvasula and
                  Nika Haghtalab},
  editor       = {Barna Saha and
                  Rocco A. Servedio},
  title        = {Stochastic Minimum Vertex Cover in General Graphs: {A} 3/2-Approximation},
  booktitle    = {Proceedings of the 55th Annual {ACM} Symposium on Theory of Computing,
                  {STOC} 2023, Orlando, FL, USA, June 20-23, 2023},
  pages        = {242--253},
  publisher    = {{ACM}},
  year         = {2023},
  url          = {https://doi.org/10.1145/3564246.3585230},
  doi          = {10.1145/3564246.3585230},
  bibsource    = {dblp computer science bibliography, https://dblp.org}
}

@inproceedings{DBLP:conf/icalp/ChenIKMR09,
  author       = {Ning Chen and
                  Nicole Immorlica and
                  Anna R. Karlin and
                  Mohammad Mahdian and
                  Atri Rudra},
  editor       = {Susanne Albers and
                  Alberto Marchetti{-}Spaccamela and
                  Yossi Matias and
                  Sotiris E. Nikoletseas and
                  Wolfgang Thomas},
  title        = {Approximating Matches Made in Heaven},
  booktitle    = {Automata, Languages and Programming, 36th International Colloquium,
                  {ICALP} 2009, Rhodes, Greece, July 5-12, 2009, Proceedings, Part {I}},
  series       = {Lecture Notes in Computer Science},
  volume       = {5555},
  pages        = {266--278},
  publisher    = {Springer},
  year         = {2009},
  url          = {https://doi.org/10.1007/978-3-642-02927-1\_23},
  doi          = {10.1007/978-3-642-02927-1\_23},
  bibsource    = {dblp computer science bibliography, https://dblp.org}
}

@inproceedings{DBLP:conf/sigecom/BehnezhadR18,
  author       = {Soheil Behnezhad and
                  Nima Reyhani},
  editor       = {{\'{E}}va Tardos and
                  Edith Elkind and
                  Rakesh Vohra},
  title        = {Almost Optimal Stochastic Weighted Matching with Few Queries},
  booktitle    = {Proceedings of the 2018 {ACM} Conference on Economics and Computation,
                  Ithaca, NY, USA, June 18-22, 2018},
  pages        = {235--249},
  publisher    = {{ACM}},
  year         = {2018},
  url          = {https://doi.org/10.1145/3219166.3219226},
  doi          = {10.1145/3219166.3219226},
  bibsource    = {dblp computer science bibliography, https://dblp.org}
}

@article{DBLP:journals/algorithmica/BansalGLMNR12,
  author       = {Nikhil Bansal and
                  Anupam Gupta and
                  Jian Li and
                  Juli{\'{a}}n Mestre and
                  Viswanath Nagarajan and
                  Atri Rudra},
  title        = {When {LP} Is the Cure for Your Matching Woes: Improved Bounds for
                  Stochastic Matchings},
  journal      = {Algorithmica},
  volume       = {63},
  number       = {4},
  pages        = {733--762},
  year         = {2012},
  url          = {https://doi.org/10.1007/s00453-011-9511-8},
  doi          = {10.1007/S00453-011-9511-8},
  bibsource    = {dblp computer science bibliography, https://dblp.org}
}

@inproceedings{DBLP:conf/sigecom/BlumDHPSS15,
  author       = {Avrim Blum and
                  John P. Dickerson and
                  Nika Haghtalab and
                  Ariel D. Procaccia and
                  Tuomas Sandholm and
                  Ankit Sharma},
  editor       = {Tim Roughgarden and
                  Michal Feldman and
                  Michael Schwarz},
  title        = {Ignorance is Almost Bliss: Near-Optimal Stochastic Matching With Few
                  Queries},
  booktitle    = {Proceedings of the Sixteenth {ACM} Conference on Economics and Computation,
                  {EC} '15, Portland, OR, USA, June 15-19, 2015},
  pages        = {325--342},
  publisher    = {{ACM}},
  year         = {2015},
  url          = {https://doi.org/10.1145/2764468.2764479},
  doi          = {10.1145/2764468.2764479},
  bibsource    = {dblp computer science bibliography, https://dblp.org}
}

@inproceedings{DBLP:conf/soda/BehnezhadBD22,
  author       = {Soheil Behnezhad and
                  Avrim Blum and
                  Mahsa Derakhshan},
  editor       = {Joseph (Seffi) Naor and
                  Niv Buchbinder},
  title        = {Stochastic Vertex Cover with Few Queries},
  booktitle    = {Proceedings of the 2022 {ACM-SIAM} Symposium on Discrete Algorithms,
                  {SODA} 2022, Virtual Conference / Alexandria, VA, USA, January 9 -
                  12, 2022},
  pages        = {1808--1846},
  publisher    = {{SIAM}},
  year         = {2022},
  url          = {https://doi.org/10.1137/1.9781611977073.73},
  doi          = {10.1137/1.9781611977073.73},
  bibsource    = {dblp computer science bibliography, https://dblp.org}
}

@inproceedings{DBLP:conf/soda/AlonRVX12,
  author       = {Noga Alon and
                  Ronitt Rubinfeld and
                  Shai Vardi and
                  Ning Xie},
  editor       = {Yuval Rabani},
  title        = {Space-efficient local computation algorithms},
  booktitle    = {Proceedings of the Twenty-Third Annual {ACM-SIAM} Symposium on Discrete
                  Algorithms, {SODA} 2012, Kyoto, Japan, January 17-19, 2012},
  pages        = {1132--1139},
  publisher    = {{SIAM}},
  year         = {2012},
  url          = {https://doi.org/10.1137/1.9781611973099.89},
  doi          = {10.1137/1.9781611973099.89},
  bibsource    = {dblp computer science bibliography, https://dblp.org}
}

@inproceedings{DBLP:conf/sigecom/AssadiKL17,
  author       = {Sepehr Assadi and
                  Sanjeev Khanna and
                  Yang Li},
  editor       = {Constantinos Daskalakis and
                  Moshe Babaioff and
                  Herv{\'{e}} Moulin},
  title        = {The Stochastic Matching Problem: Beating Half with a Non-Adaptive
                  Algorithm},
  booktitle    = {Proceedings of the 2017 {ACM} Conference on Economics and Computation,
                  {EC} '17, Cambridge, MA, USA, June 26-30, 2017},
  pages        = {99--116},
  publisher    = {{ACM}},
  year         = {2017},
  url          = {https://doi.org/10.1145/3033274.3085146},
  doi          = {10.1145/3033274.3085146},
  bibsource    = {dblp computer science bibliography, https://dblp.org}
}

@article{DBLP:journals/corr/abs-2605-14195,
  author       = {Sara Ahmadian and
                  Edith Cohen and
                  Mohammad Roghani},
  title        = {Stochastic Matching via Local Sparsification},
  journal      = {CoRR},
  volume       = {abs/2605.14195},
  year         = {2026},
  url          = {https://doi.org/10.48550/arXiv.2605.14195},
  doi          = {10.48550/ARXIV.2605.14195},
  eprinttype   = {arXiv},
  eprint       = {2605.14195},
  bibsource    = {dblp computer science bibliography, https://dblp.org}
}

@inproceedings{DBLP:conf/soda/AssadiB19,
  author       = {Sepehr Assadi and
                  Aaron Bernstein},
  editor       = {Jeremy T. Fineman and
                  Michael Mitzenmacher},
  title        = {Towards a Unified Theory of Sparsification for Matching Problems},
  booktitle    = {2nd Symposium on Simplicity in Algorithms, {SOSA} 2019, San Diego,
                  CA, USA, January 8-9, 2019},
  series       = {OASIcs},
  volume       = {69},
  pages        = {11:1--11:20},
  publisher    = {Schloss Dagstuhl - Leibniz-Zentrum f{\"{u}}r Informatik},
  year         = {2019},
  url          = {https://doi.org/10.4230/OASIcs.SOSA.2019.11},
  doi          = {10.4230/OASICS.SOSA.2019.11},
  bibsource    = {dblp computer science bibliography, https://dblp.org}
}
\bibliographystyle{plain}

\end{document}